\documentclass[pdflatex,iicol,sn-apa]{sn-jnl}

\usepackage{graphicx}%
\usepackage{multirow}%
\usepackage{amsmath,amssymb,amsfonts}%
\usepackage{amsthm}%
\usepackage{array}
\usepackage{mathrsfs}%
\usepackage[title]{appendix}%
\usepackage{xcolor}%
\usepackage{textcomp}%
\usepackage{manyfoot}%
\usepackage{booktabs}%
\usepackage{algorithm}%
\usepackage{algpseudocode}%
\usepackage{listings}%

\usepackage{soul, color, xcolor}
\usepackage{CJK}
\usepackage{booktabs}
\usepackage{graphicx}
\usepackage{subcaption}
\usepackage{makecell}
\usepackage{colortbl}
\usepackage{hyperref}
\usepackage{xurl}
\usepackage{xpatch}

\makeatletter
\newcommand{\SNmarkwarning}[1]{%
  \PackageWarningNoLine{sn-author-marks}{Could not patch #1}%
}

\xpatchcmd{\@@corrauthor}
  {{*}\hskip-1pt}{{\textdagger}\hskip-1pt}
  {}{\SNmarkwarning{corresponding author mark}}

\xpatchcmd{\@@coraddress}
  {*}{\textdagger}
  {}{\SNmarkwarning{corresponding affiliation mark}}

\xpatchcmd{\@maketitle}
  {\ifnum\aucount>1*}
  {\ifnum\aucount>1\relax\textdagger\ }
  {}{\SNmarkwarning{corresponding email mark}}

\xpatchcmd{\equalcont}
  {$^{\dagger}$}{\textsuperscript{*}}
  {}{\SNmarkwarning{equal contribution author mark}}

\xpatchcmd{\@maketitle}
  {$^{\dagger}$\@equalconttext}
  {\textsuperscript{*}\ \@equalconttext}
  {}{\SNmarkwarning{equal contribution note mark}}
\makeatother

\newcommand{\CASAblock}[3]{%
  \par\nointerlineskip\noindent
  \colorbox{#1}{%
    \begin{minipage}{\dimexpr\linewidth-2\fboxsep\relax}
      \raggedright
      \textbf{#2}\par
      \begin{algorithmic}[1]
        \raggedright
        #3%
      \end{algorithmic}
    \end{minipage}%
  }\par
}

\theoremstyle{thmstyleone}%
\theoremstyle{thmstyletwo}%

\theoremstyle{thmstylethree}%

\begin{document}

\title[Article Title]{Beyond Isolated Models: Conflict-Aware Knowledge Reuse for Multimodal Depression Recognition}



\author[1,2]{\fnm{Jiuyi} \sur{Chen}}
\equalcont{These authors contributed equally to this work.}
\author[1,2]{\fnm{Mingkui} \sur{Tan}}
\equalcont{These authors contributed equally to this work.}
\author*[2]{\fnm{Hongyang} \sur{Yu}}\email{yuhy01@pcl.ac.cn}
\author*[3]{\fnm{Runhao} \sur{Zeng}}\email{zengrh@smbu.edu.cn}

\affil[1]{\orgname{South China University of Technology}, \orgaddress{\city{Guangzhou}, \postcode{510641}, \country{China}}}
\affil[2]{\orgname{Pengcheng Laboratory}, \orgaddress{\city{Shenzhen}, \postcode{518055}, \country{China}}}
\affil[3]{\orgname{Shenzhen MSU-BIT University}, \orgaddress{\city{Shenzhen}, \postcode{518172},\country{China}}}


\abstract{
Depression recognition models are often developed independently across heterogeneous scenarios due to privacy and data-use restrictions, leaving potentially complementary expertise isolated within individual models. We investigate a reciprocal model collaboration setting, where each participant contributes a specialized model and, in return, gains access to collective expertise to enhance its existing capabilities and support additional modalities, without revisiting source data or requiring further source-side training. However, directly merging heterogeneous experts can introduce destructive parameter interference, undermining the mutual benefits of collaboration. To address this challenge, we propose CASA (Conflict-Aware Sharing and Adaptation), a target-oriented framework that balances collective knowledge sharing with individual expertise preservation. CASA regulates the strength and scope of knowledge sharing through factor-specific conflict calibration and selective rank-channel fusion, reuses modality-specific projectors, and adapts the merged model using unlabeled target inputs. Experiments on AVEC 2014, EATD, and D-Vlog show that CASA improves or preserves performance across all 12 native-modality configurations, increasing mean Macro-F1 from 59.75\% to 63.19\%, while five representative merging baselines degrade average performance. Across 18 modality-expansion configurations, CASA achieves 67.17\% mean Macro-F1, approaching that of dedicated supervised models (68.36\%) without additional target-side supervision. These results highlight the potential of reciprocal model collaboration to turn isolated expertise into shared capabilities while preserving individual strengths.
}





\maketitle



\section{Introduction}
\label{sec:introduction}

Depression severely impairs daily functioning and overall quality of life~\citep{0WHOonline,1MALHI20261738}, motivating the development of multimodal recognition models to assist clinical assessment~\citep{he2026lmvd, lu2022postgraduate,shangguan2025facial,depressionnaodian}.
However, privacy and data-use restrictions often limit the sharing of depression datasets across institutions~\citep{8Eden2025}.
Consequently, research teams typically develop models independently using locally available data.
Differences in language, participant populations, acquisition conditions, and input modalities lead these models to acquire distinct forms of expertise.
Despite addressing the same depression recognition task, their potentially complementary knowledge remains largely isolated within individual models.

\begin{figure*}[t]
    \centering
    \includegraphics[width=0.96\textwidth]{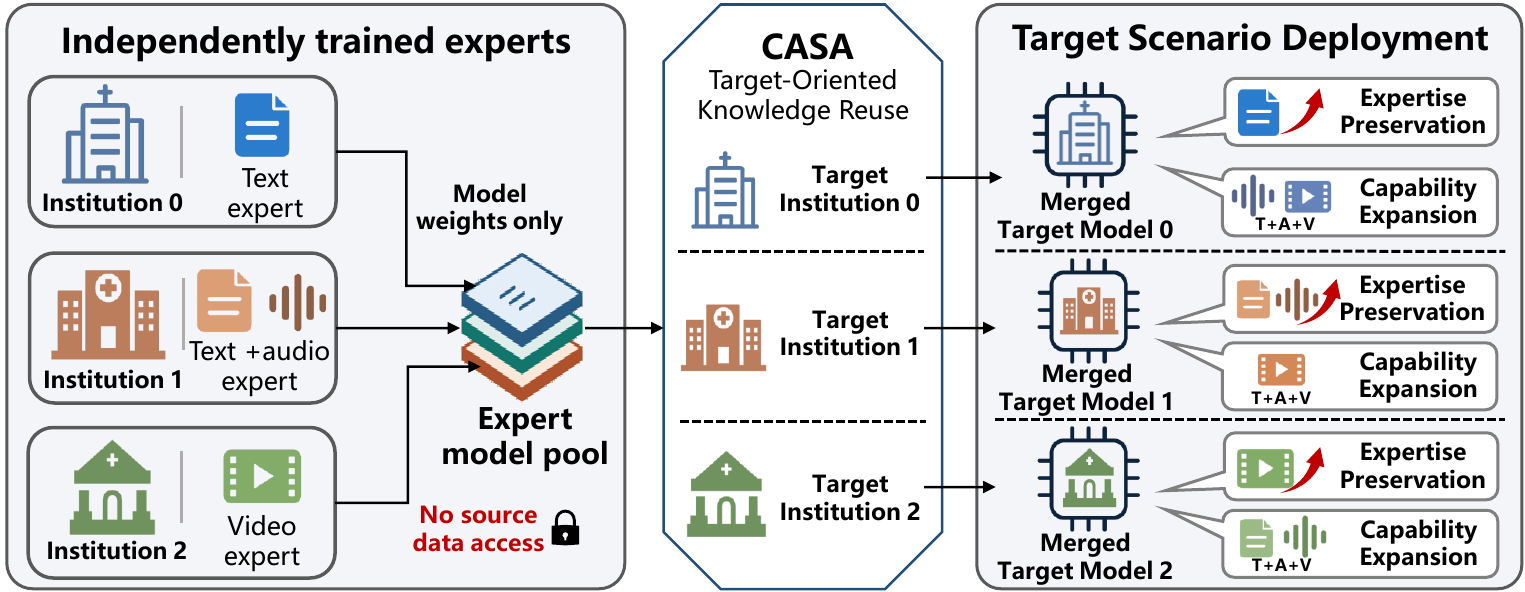}
    \caption{Reciprocal model collaboration for multimodal depression recognition. Each participant contributes an independently trained expert and can leverage the shared model pool to preserve or enhance its existing recognition capabilities and support additional modalities. CASA enables target-oriented knowledge reuse without accessing source training data or requiring further source-side training.}
    \label{fig:posthoc_collaboration}
\end{figure*}

These independently trained models represent valuable yet underutilized sources of expertise.
Text-based experts capture semantic cues from patient narratives~\citep{lho2025patientnarratives}, audio--text experts exploit interactions between linguistic content and vocal prosody~\citep{EATD}, and video-based experts capture behavioral cues such as facial dynamics~\citep{niu2024depressionmlp}.
Although a single institution may lack the data and annotation resources needed to develop experts for all modalities, collaboration among existing models offers an alternative pathway.
We envision a \textbf{\emph{reciprocal model collaboration} setting}, in which each participant contributes a specialized model and, in return, gains access to the collective expertise of other participants.
As illustrated in Fig.~\ref{fig:posthoc_collaboration}, an institution contributing a text-based expert may enhance its existing text-based recognition capability while gaining the ability to process audio and visual inputs.
Such reciprocal benefits provide a practical motivation for model sharing: each participant can be both a contributor to and a beneficiary of collective expertise.
This motivates our central research question: \textbf{\emph{Rather than collecting more labeled data and training increasingly comprehensive models~\citep{chen2026scdmllm}, can independently trained depression recognition models enhance and expand one another's capabilities?}}

Conventional federated learning (FL) enables collaboration without pooling raw data but typically requires participating institutions to coordinate local training and parameter aggregation~\citep{mcmahan2017fedavg}.
Our setting begins at a different stage, after the models have already been trained independently.
Each participant can take its existing model as an \emph{anchor model} and leverage external experts from a shared model pool, together with its own unlabeled target inputs.
Neither access to source training data nor further source-side training is required.
The objective is to preserve or enhance the anchor's recognition performance on its original modalities and extend its recognition capability to newly available modalities without additional target-side supervised training.

Model merging offers a direct approach to reusing independently trained experts~\citep{wortsman2022model,akiba2025evolutionary,li2025multi}.
However, realizing mutually beneficial collaboration is nontrivial.
The diversity that makes external expertise potentially valuable may also introduce incompatible parameter updates.
Even when experts share a pretrained large language model (LLM) backbone, their independently learned low-rank adaptation (LoRA) parameters can interfere with one another when directly combined~\citep{yadav2023ties}.
Indeed, our experiments show that representative merging methods substantially degrade average recognition performance relative to the original models.
For model collaboration to be attractive, participants should be able to benefit from external expertise without sacrificing their existing capabilities.
\textbf{The central challenge is therefore to reconcile \emph{collective knowledge sharing with individual expertise preservation}.}

To address this challenge, we propose \textbf{CASA (Conflict-Aware Sharing and Adaptation)}, a target-oriented framework that selectively incorporates external expertise while preserving anchor-specific parameters.
CASA operates on independently trained LoRA experts sharing a common pretrained backbone and regulates knowledge sharing from three complementary perspectives: \emph{sharing strength}, \emph{sharing scope}, and \emph{target context}.

\textbf{First}, to regulate the \emph{sharing strength}, the Asymmetric Conflict-Calibration Prior (ACCP) accounts for the distinct conflict patterns of the LoRA $A$ and $B$ factors.
It measures directional, sign, and scale conflicts separately for the two factors to calibrate their initial anchor--external fusion weights.
\textbf{Second}, to regulate the \emph{sharing scope}, the Conflict-guided Shared--Anchor Partition (CSAP) addresses potential misalignment between independently trained adapters, as noted in the work~\citep{li2026tspa}.
It aligns rank channels to the anchor, selectively merges low-conflict channels, and retains the original anchor parameters in the remaining channels.
Modality-specific projectors are inherited from the corresponding experts to support additional input modalities.
\textbf{Third}, since parameter compatibility alone cannot fully characterize the \emph{target context}, we employ dual-level test-time adaptation (Dual TTA) to refine the fusion coefficients and adjust the RMSNorm scaling parameters using unlabeled target inputs.

We evaluate CASA using experts independently trained on three heterogeneous depression recognition benchmarks: AVEC 2014~\citep{AVEC2014}, EATD~\citep{EATD}, and D-Vlog~\citep{DVlog}.
Across 12 native-modality configurations, CASA improves performance in eight and preserves it in the remaining four, increasing mean Macro-F1 from 59.75\% to 63.19\%, whereas all five representative merging baselines degrade average performance.
Notably, every evaluated expert pool contains participants that benefit from collaboration, with no participant experiencing a decline in native-modality Macro-F1.
Across 18 independently adapted modality-expansion configurations, CASA achieves a mean Macro-F1 of 67.17\%, approaching that of dedicated multimodal models trained with target-domain supervision (68.36\%) and outperforming them in nine configurations.
These results highlight the potential of reciprocal model collaboration to transform isolated expertise into shared capabilities while preserving individual strengths.

Our main contributions are threefold:
\begin{itemize}
    \item We investigate a reciprocal model collaboration setting for multimodal depression recognition, in which participants contribute independently trained experts and can leverage collective knowledge to enhance their existing capabilities and support additional modalities, without revisiting source data or requiring further source-side training.

    \item We propose CASA, a conflict-aware sharing and adaptation framework that balances collective knowledge sharing with individual expertise preservation. It integrates factor-specific conflict calibration, anchor-preserving rank-channel fusion, and unlabeled target-side adaptation to mitigate negative transfer when incorporating external expertise.

    \item Through systematic experiments on three heterogeneous depression recognition benchmarks, we demonstrate the potential of mutually beneficial model collaboration in preserving native recognition capabilities and enabling competitive modality expansion. Controlled parameter-injection experiments and mechanism-level analyses further provide empirical insights into the relationship between parameter compatibility and knowledge transferability.
\end{itemize}

This paper is organized as fol1ows: Section \ref{sec:relatedworks} provides a review of prior research on multimodal depression recognition and Model Merging. 
The proposed CASA architecture is presented in Section \ref{sec:methodology}. Section \ref{sec:experimental_setup} and Section \ref{sec:results_analysis} describe the dataset employed and preprocessed in this study and reports the experimental results. Section \ref{sec:discussion} dicuss the limitations and future directions of this work. Finally, Section \ref{conclusion} concludes the paper.

\section{Related Work}
\label{sec:relatedworks}

\subsection{Multimodal Depression Recognition}
\label{sec:related_depression}

Multimodal depression recognition integrates complementary linguistic, acoustic, and visual cues to support clinical assessment. Earlier deep learning approaches focus on cross-modal interaction and data scarcity---for example, enhancing speech representations via text-guided feature reconstruction and bidirectional cross-attention~\citep{chen2025textguided}, or jointly optimizing audio--text-to-visual feature synthesis with depression recognition~\citep{yang2026cmgvs}.

More recently, large language models (LLMs) have been adapted to unify multimodal reasoning and assessment. DepressInstruct~\citep{li2026depressinstruct} instruction-tunes a speech-language model on paired audio, transcripts, and affective descriptions, while MLLM-DR~\citep{zhang2026mllmdr} employs a lightweight query module to extract audiovisual cues for joint severity scoring and rationale generation. To handle cross-scenario heterogeneity and missing modalities, SCD-MLLM~\citep{chen2026scdmllm} introduces a multi-source adapter and modality-aware fusion trained jointly across multiple datasets.

Despite strong progress, these methods rely on centralized or joint multimodal training with direct access to labeled source datasets. In contrast, we address \emph{post-hoc} knowledge reuse across independently trained, shared-backbone LoRA experts when source data are inaccessible and source institutions cannot participate in further training. By coupling conflict-aware model merging with lightweight unlabeled target-side adaptation, our CASA preserves an anchor model's native recognition capabilities while extending it to additional modalities.

\subsection{Federated Learning and Model Merging}
\label{sec:related_merging}
Federated learning (FL) enables cross institutional collaboration without centralizing raw data. Classical FedAvg~\citep{mcmahan2017fedavg} alternates local updates and server aggregation over multiple communication rounds. Recent variants reduce coordination overhead: MA-Echo~\citep{su2023maecho} achieves one-shot aggregation using client-side feature projection matrices, while YOCO~\citep{xu2025yoco} applies sign-consistency and sparsity regularization to LoRA $B$ and $A$ during local training to mitigate aggregation conflicts. However, even one-shot or LoRA-aware FL requires intervening during local training or accessing local client data---conditions that cannot be met once institutions have independently finalized their checkpoints.

Model merging directly reuses trained checkpoints without source-side retraining. TIES-Merging~\citep{yadav2023ties} trims low-magnitude updates and resolves element-wise sign conflicts, while AdaMerging~\citep{14yangadamerging} optimizes task- or layer-wise merging coefficients via entropy minimization on unlabeled inputs. Extending merging to multimodal LLMs, ModelCompose~\citep{chen2024modelcompose} reuses modality encoders while fusing language-model weights to expand supported modalities.Recent LoRA-specific merging methods explicitly exploit low-rank adapter geometry: KnOTS~\citep{stoica2025knots} aligns adapters in a shared subspace via joint SVD; TSPA~\citep{li2026tspa} performs two-stage alignment across attention and LoRA weights; LoRA-LEGO~\citep{zhao2025loralego} decomposes adapters into rank-one units for cluster-based reassembly; DO-Merging~\citep{zheng2026domerging} decouples magnitude and direction under orthogonality constraints; and Crowded in B-Space~\citep{tang2026crowded} reveals asymmetric conflict patterns between $A$ and $B$, suppressing over-crowded directions in $B$. While these advances underscore the importance of structural compatibility, they predominantly target symmetric multi-task fusion rather than asymmetric, anchor-preserving knowledge transfer across highly heterogeneous clinical scenarios and modalities.

Building on these structural insights, CASA formulates an anchor-centric merging framework for cross-scenario depression recognition. It jointly regulates factor-specific sharing strength (ACCP) and rank-channel sharing scope (CSAP) relative to the target anchor, then refines the merged model on unlabeled target inputs---enabling both native-capability preservation and modality expansion without source data or target supervision.

\subsection{Test-Time Adaptation}
\label{sec:related_tta}

Test-time adaptation (TTA) updates models using unlabeled test inputs
to address distribution shifts between training and deployment.
Tent~\citep{wang2021tent} minimizes prediction entropy by adapting
the affine parameters of normalization layers.
EATA~\citep{21niueata} further selects reliable, nonredundant samples
and regularizes model parameters to reduce forgetting.
For model merging, AdaMerging~\citep{14yangadamerging} optimizes
fusion coefficients using unlabeled samples to adjust the
contributions of different sources.

Building on these ideas, we apply dual-level test-time adaptation
(Dual TTA) within the fusion structure established by ACCP and CSAP.
We sequentially update the fusion coefficients and the learnable
RMSNorm scaling parameters. These updates adjust source contributions
and how the language model processes merged representations,
respectively. The source LoRA parameters, shared-channel partition,
and modality projectors remain fixed throughout adaptation.
This process further adapts the merged model to the target
input distribution.

\section{Methodology}
\label{sec:methodology}

\subsection{Problem Formulation and Overview}
\label{sec:problem_overview}

\textbf{Notation.}
Let $S_i=(D_i,M_i,m_i,j_i)$ denote the $i$-th depression recognition
scenario ($i\in\{0,\ldots,N-1\}$), characterized by its local training
dataset $D_i$, independently trained expert $M_i$, input modality
configuration $m_i\subseteq\mathcal{V}=\{t,a,v\}$ (text, audio, and video),
and interaction protocol $j_i$ (e.g., interview, questionnaire, or
self-narration).

All experts share a pretrained large language model (LLM) backbone and
acquire scenario-specific expertise through LoRA fine-tuning~\citep{16lora}.
For each LoRA-equipped linear layer of expert $M_i$,
\begin{equation}
    W_i=W_{\mathrm{base}}+\Delta W_i,
    \qquad
    \Delta W_i=\alpha_{\mathrm{L}}B_iA_i,
\end{equation}
where $W_{\mathrm{base}}$ denotes the shared pretrained weights,
$A_i\in\mathbb{R}^{r\times d_{\mathrm{in}}}$ and
$B_i\in\mathbb{R}^{d_{\mathrm{out}}\times r}$ are the rank-$r$ down-
and up-projection factors, and $\alpha_{\mathrm{L}}$ is the common
LoRA scaling factor. Modality projectors $P_i^a$ and $P_i^v$,
where available, map audio and video features into the shared LLM
embedding space.

\textbf{Problem formulation.}
We consider reciprocal model collaboration among independently trained
experts with potentially complementary expertise. Let
$\mathcal{P}=\{M_i\}_{i=0}^{N-1}$ denote the shared expert pool.
In this work, we focus on pools of three experts with text,
text--audio, and video input configurations, respectively ($N=3$).
Each participant contributes its existing expert and can, in turn,
leverage the expertise of others, without accessing the original
training data or requiring further source-side training. For
participant $i$, $M_i$ serves as the \emph{anchor model}, while
$\mathcal{P}\setminus\{M_i\}$ provides external knowledge. Given a
target modality configuration $m_{\mathrm{tar}}$ and its unlabeled
input stream $\mathcal{U}_i^{(m_{\mathrm{tar}})}$, the adapted model is
\begin{equation}
    M_i^{*}(m_{\mathrm{tar}})
    =
    \mathcal{F}\!\left(
        M_i,\mathcal{P}\setminus\{M_i\};
        m_{\mathrm{tar}},
        \mathcal{U}_i^{(m_{\mathrm{tar}})}
    \right),
\end{equation}
where $\mathcal{F}$ denotes model merging and target-side adaptation.
Thus, each participant obtains a model tailored to its own scenario
and modality requirements. For the remainder of the paper, we take
participant $i=0$ as the target, denote its anchor by $M_0$, the
external experts by $\mathcal{M}_s=\{M_i\}_{i=1}^{N-1}$, and its
adapted model by \(M_{\mathrm{merge}}=M_0^*(m_{\mathrm{tar}})\). For simplicity, we omit the modality superscript in \(\mathcal U_0^{(m_{\mathrm{tar}})}\) and denote the corresponding unlabeled stream by \(\mathcal U_0\) hereafter.

We investigate two complementary objectives:
\begin{itemize}
    \item \textbf{Native capability preservation and enhancement}
    ($m_{\mathrm{tar}}=m_0$): preserve or improve recognition performance
    on the anchor's original modalities.
    \item \textbf{Modality capability expansion}
    ($m_{\mathrm{tar}}=m_+$, where $m_0\subsetneq m_+$):
    support additional modalities through external expertise and inherited
    projectors, without additional target-side supervised training.
\end{itemize}
Each target modality configuration must be supported by the expert pool
and available in the target scenario, and is adapted independently using
its corresponding unlabeled inputs.

\begin{figure*}[t]
    \centering
    \includegraphics[width=\textwidth]{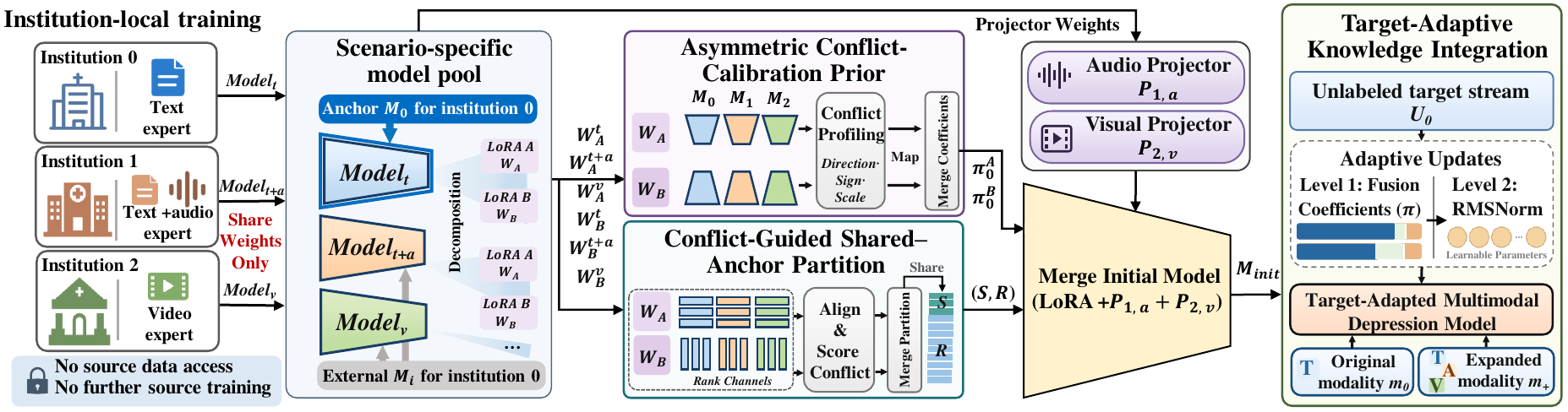}
    \caption{Overview of CASA. Independently trained experts
contribute only their model weights to a shared expert pool.
ACCP and CSAP regulate the strength and scope of knowledge
sharing, respectively, as detailed in
Fig.~\ref{fig:accp_csap_framework}. Dual TTA further refines the
fusion coefficients and RMSNorm scales using unlabeled target
inputs, while keeping the channel partition and modality
projectors fixed. The resulting model supports both original
and expanded input modalities for depression recognition.}
    \label{fig:casa_framework}
    \vspace{-0.3cm}
\end{figure*}

\textbf{Overview.}
We propose \textbf{CASA (Conflict-Aware Sharing and Adaptation)} to
balance collective knowledge sharing with individual expertise
preservation through three complementary mechanisms.
The Asymmetric Conflict-Calibration Prior (ACCP) specific fusion weights initializes factor-specific fusion priors for balancing anchor preservation and external knowledge integration to regulate \emph{sharing strength}
(Sec.~\ref{sec:ACCP}). The Conflict-Guided Shared--Anchor Partition
(CSAP) aligns rank channels and selectively merges low-conflict
channels while retaining the remaining anchor parameters to regulate
\emph{sharing scope} (Sec.~\ref{sec:CSAP}). Dual-Level Test-Time
Adaptation (Dual TTA) then refines fusion coefficients and RMSNorm
scaling parameters using unlabeled target inputs, with the partition
and expert LoRA factors fixed (Sec.~\ref{sec:TTA}). For modality
expansion, the required projectors are inherited from the corresponding
experts and kept frozen. Figure~\ref{fig:casa_framework} illustrates
CASA, and Algorithm~\ref{alg:casa_lora_pipeline} summarizes the process
for an individual participant.

\begin{algorithm}[t]
\caption[CASA merging and adaptation]{%
    \small CASA merging and adaptation}
\label{alg:casa_lora_pipeline}
\small
\setlength{\fboxsep}{4pt}

\algrenewcommand\algorithmicindent{1em}
\algrenewcommand\alglinenumber[1]{\footnotesize #1:}
\algrenewcommand\algorithmicrequire{%
    \makebox[3.6em][l]{\textbf{Input}}}
\algrenewcommand\algorithmicensure{\textbf{Output}}
\raggedright

\begin{algorithmic}
    \Require \parbox[t]{\dimexpr\linewidth-3.1em\relax}{%
        \raggedright Target anchor $M_0$,
        external experts $\mathcal{M}_s=\{M_i\}_{i=1}^{N-1}$,
        target modality configuration $m_{\mathrm{tar}}$,
        and unlabeled target stream $\mathcal{U}_0$}
    \Ensure Online predictions $\{\hat{y}_t\}$
        and adapted model $M_{\mathrm{merge}}$
\end{algorithmic}

\CASAblock{black!2}
{1. Conflict-aware sharing configuration}{%
    \For{each LoRA factor $p\in\{A,B\}$}
        \State Calibrate $\pi_0^{p,(0)}$ using ACCP.
        \State Set $\pi_s^{p,(0)}\gets(1-\pi_0^{p,(0)})/(N-1)$
           for $1\leq s<N$.
    \EndFor
    \State Construct the initial factor-specific coefficients
           $\boldsymbol{\pi}^{A,(0)}$ and $\boldsymbol{\pi}^{B,(0)}$.
    \For{each LoRA module}
        \State Align external rank channels to the anchor using CSAP.
        \State Select the lowest-conflict channels as $\mathcal{S}$.
        \State Assign the remaining channels to $\mathcal{R}$.
    \algstore{casaPartition}
}

\CASAblock{black!4}
{2. Selective knowledge integration}{%
    \algrestore{casaPartition}
        \State Fuse $A$ rows and $B$ columns in $\mathcal S$
       using their respective ACCP priors.
        \State Retain the anchor parameters in $\mathcal{R}$ unchanged.
    \EndFor
    \State Attach the modality projectors required by $m_{\mathrm{tar}}$
           to obtain $M_{\mathrm{init}}$.
    \algstore{casaMerge}
}

\CASAblock{black!2}
{3. Unlabeled target-side adaptation}{%
    \algrestore{casaMerge}
    \State Initialize the model with $M_{\mathrm{init}}$.
    \State Keep expert LoRA factors, partitions, and projectors fixed.
    \For{each sample $u_t$ in $\mathcal{U}_0$}
        \State Update the causal target buffer $\mathcal{B}_t$ with $u_t$.
        \State Refine fusion coefficients in $\mathcal{S}$ using $\mathcal{B}_t$.
        \State Fix the coefficients and update RMSNorm scales using
               selected samples.
        \State Predict $\hat{y}_t$ for the current sample $u_t$.
    \EndFor
    \State Denote the final adapted model by $M_{\mathrm{merge}}$.
    \State \Return $\{\hat y_t\}$ and $M_{\mathrm{merge}}$.
}
\vspace{-0.1cm}
\end{algorithm}

\subsection{Conflict-Aware Calibration of Knowledge Sharing}
\label{sec:ACCP}

Excessive sharing may introduce conflicting updates, whereas insufficient
sharing may limit collaboration benefits. Moreover, LoRA's down-projection
($A$) and up-projection ($B$) factors can exhibit distinct interference
patterns during merging, as noted in~\citep{tang2026crowded}. We therefore introduce the
\textbf{Asymmetric Conflict-Calibration Prior (ACCP)} to initialize
factor-specific anchor--external fusion weights based on directional,
sign, and scale conflicts.

\subsubsection{Parameter Conflict Measurement}

TIES-Merging highlights sign interference~\citep{yadav2023ties}, while
DO-Merging demonstrates the relevance of magnitude discrepancies in
LoRA merging~\citep{zheng2026domerging}. Inspired by these observations,
we measure conflicts between anchor $M_0$ and external expert $M_i$
($i=1,\ldots,N-1$) from three perspectives.

For $p\in\{A,B\}$, let $\theta^p_{i,\ell,k}$ denote the LoRA
factor matrix of expert $M_i$ at layer $\ell$ and projection site
$k\in\mathcal{K}_{\ell,p}$ (e.g., \texttt{q\_proj} or \texttt{v\_proj}).

\textbf{Directional conflict.}
Global directional discrepancy is measured by
\begin{equation}
d^{\mathrm{dir},p}_{i,\ell,k}
=
\frac{
1-
\cos\!\left(
\operatorname{vec}(\theta^p_{0,\ell,k}),
\operatorname{vec}(\theta^p_{i,\ell,k})
\right)
}{2},
\end{equation}
where $\operatorname{vec}(\cdot)$ flattens the matrix. Throughout ACCP and CSAP, we set the cosine similarity to zero when either argument has zero norm.

\textbf{Sign conflict.}
Let $\Omega^p_{i,\ell,k}$ contain positions where at least one
matrix entry is nonzero. Element-wise sign disagreement is
\begin{equation}
\begin{aligned}
\Omega^p_{i,\ell,k}
&=
\left\{
u:
|\theta^p_{0,\ell,k}[u]|
+
|\theta^p_{i,\ell,k}[u]|>0
\right\},\\
d^{\mathrm{sign},p}_{i,\ell,k}
&=
\frac{1}{|\Omega^p_{i,\ell,k}|}
\sum_{u\in\Omega^p_{i,\ell,k}}
\mathbf{1}\!\left[
\theta^p_{0,\ell,k}[u]\,
\theta^p_{i,\ell,k}[u]<0
\right].
\end{aligned}
\end{equation}
The score is zero if $\Omega^p_{i,\ell,k}$ is empty.

\textbf{Scale conflict.}
Relative magnitude discrepancy is measured by
\begin{equation}
d^{\mathrm{scale},p}_{i,\ell,k}
=
\left|
\log
\frac{
\|\theta^p_{i,\ell,k}\|_F+\varepsilon
}{
\|\theta^p_{0,\ell,k}\|_F+\varepsilon
}
\right|,
\end{equation}
where $\|\cdot\|_F$ denotes the Frobenius norm and $\varepsilon>0$
ensures numerical stability.

\begin{figure}[t]
    \centering
    \includegraphics[width=0.94\columnwidth]{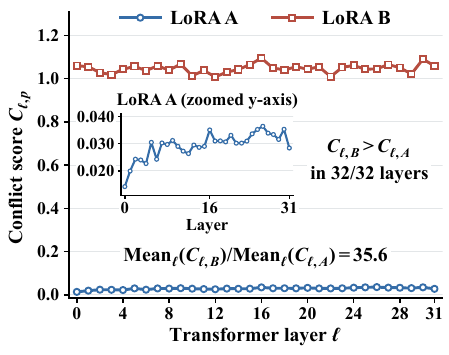}
    \caption{Layer-wise conflict scores $C_{\ell,A}$ and $C_{\ell,B}$
    for P1 with the EATD text expert as anchor. The inset magnifies the
    $A$-factor curve, illustrating distinct conflict profiles.}
    \label{fig:lora_ab_conflict}
    \vspace{-0.5cm}
\end{figure}

\textbf{Layer-wise conflict aggregation.}
For each conflict type
$h\in\{\mathrm{dir},\mathrm{sign},\mathrm{scale}\}$, scores are
aggregated across external experts and projection sites:
\begin{equation}
\begin{aligned}
D^h_{\ell,p}
&=
\frac{
\displaystyle
\sum_{i=1}^{N-1}
\sum_{k\in\mathcal{K}_{\ell,p}}
n_{\ell,k,p}\,d^{h,p}_{i,\ell,k}
}{
\displaystyle
(N-1)\sum_{k\in\mathcal{K}_{\ell,p}}n_{\ell,k,p}
},\\
C_{\ell,p}
&=
D_{\ell,p}^{\mathrm{dir}}
+
D_{\ell,p}^{\mathrm{sign}}
+
\lambda_{\mathrm{scale}}D_{\ell,p}^{\mathrm{scale}},
\end{aligned}
\end{equation}
where $n_{\ell,k,p}$ is the number of parameters in the corresponding
factor matrix and $\lambda_{\mathrm{scale}}=0.25$ balances the scale
term. Figure~\ref{fig:lora_ab_conflict} illustrates distinct $A/B$
conflict profiles in a representative pool, motivating separate
calibration. These scores are geometric diagnostics under the existing
LoRA parameterization, rather than direct measures of transfer performance
or functional incompatibility.

\subsubsection{Factor-Specific Anchor--External Weight Initialization}

To capture both typical and high-conflict layers, we summarize the
layer-wise scores using their median and upper-tail mean:
\begin{equation}
\begin{aligned}
\bar C_p
&= (1-\omega)\operatorname{Median}_{\ell}(C_{\ell,p})\\
&\quad + \omega\operatorname{Mean}\!\left(
  \operatorname{Top}_{\eta}\{C_{\ell,p}\}_{\ell}
  \right),
\end{aligned}
\end{equation}
where $\omega\in[0,1]$ balances the two statistics and
$\operatorname{Top}_{\eta}$ selects the top $\eta$ fraction of layers.

\begin{figure*}[t]
    \centering
    \includegraphics[width=\textwidth]
    {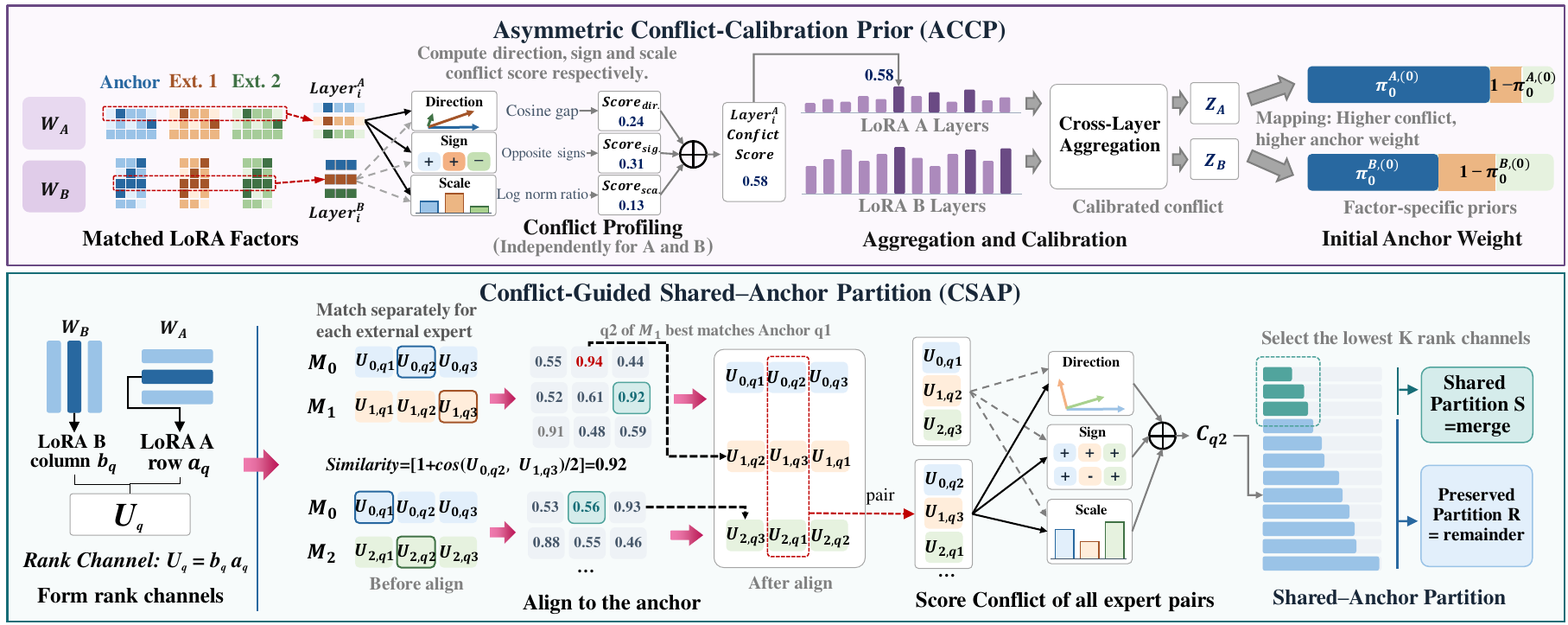}
    \caption{Detailed mechanisms of ACCP and CSAP.
    \textbf{Top.} ACCP measures directional, sign, and scale
    conflicts separately for LoRA factors $A$ and $B$.
    Cross-layer aggregation yields factor-specific priors,
    with higher conflict assigning greater initial weight
    to the anchor.
    \textbf{Bottom.} CSAP aligns rank channels with the anchor
    based on rank-one similarity and evaluates channel-wise
    conflicts across all expert pairs. The $K$ lowest-conflict
    channels form the shared set $\mathcal{S}$, while the
    remaining channels $\mathcal{R}$ retain their original
    anchor parameters.}
    \label{fig:accp_csap_framework}
    \vspace{-0.4cm}
\end{figure*}

Since raw $A/B$ scores are not directly comparable, each factor $\bar C_p$ is
normalized against its label-free reference distribution
$\mathcal{H}_p$ of conflict statistics precomputed across candidate
expert-pool configurations. The normalized score and initial anchor
weight are
\begin{equation}
\begin{aligned}
z_p
&=
\operatorname{clip}_{[0,1]}
\left(
\frac{
\bar{C}_p-Q_{0.10}(\mathcal{H}_p)
}{
Q_{0.90}(\mathcal{H}_p)-Q_{0.10}(\mathcal{H}_p)
}
\right),\\
&\pi_0^{p,(0)}
= L_p+(U_p-L_p)z_p^\gamma,
\end{aligned}
\end{equation}
where $Q_{0.10}$ and $Q_{0.90}$ denote the 10th and 90th percentiles,
$0<L_p<U_p<1$ bounds the initial weight, and $\gamma>0$ controls
the nonlinear response. Higher conflict leads to greater reliance
on the anchor, whereas lower conflict permits stronger incorporation
of external expertise. The remaining weight is uniformly distributed
among external experts:
\begin{equation}
\begin{aligned}
\pi_s^{p,(0)}
&=\frac{1-\pi_0^{p,(0)}}{N-1},
\quad s=1,\ldots,N-1,\\
\boldsymbol{\pi}^{p,(0)}
&=\bigl(\pi_s^{p,(0)}\bigr)_{s=0}^{N-1},
\quad p\in\{A,B\}.
\end{aligned}
\end{equation}
Thus, ACCP initializes the overall sharing strength separately for
$A$ and $B$, without differentiating individual external experts.
Its priors are applied within the shared channels identified by CSAP
and subsequently refined by Dual TTA (Secs.~\ref{sec:CSAP}
and~\ref{sec:TTA}).

\subsection{Anchor-Preserving Selective Knowledge Sharing}
\label{sec:CSAP}

While ACCP calibrates sharing strength, indiscriminate fusion across
all rank channels may introduce conflicting updates. Inspired by
rank-level composability and subspace alignment~\citep{zhao2025loralego,stoica2025knots},
we introduce the \textbf{Conflict-Guided Shared--Anchor Partition (CSAP)}
to regulate the \emph{sharing scope}. CSAP aligns external rank channels
to the anchor, estimates channel conflicts across experts, and partitions
each LoRA module into shared and anchor-preserved sets.

\subsubsection{Channel Conflict and Shared-Channel Selection}

Consider a LoRA module at layer $\ell$ and projection site $k$.
We omit these indices when describing alignment and channel selection
within a single module.
Let $s=0$ denote the anchor and $s\in\{1,\ldots,N-1\}$ index external
experts. The $q$-th rank channel ($q\in\{1,\ldots,r\}$) and its
rank-one update are
\begin{equation}
\begin{aligned}
a_{s,q}&=A_s[q,:]\in\mathbb{R}^{1\times d_{\mathrm{in}}},\\
b_{s,q}&=B_s[:,q]\in\mathbb{R}^{d_{\mathrm{out}}\times 1},\\
U_{s,q}&=b_{s,q}a_{s,q}
\in\mathbb{R}^{d_{\mathrm{out}}\times d_{\mathrm{in}}}.
\end{aligned}
\end{equation}
The LoRA update is the sum of these rank-one components, up to the
common scaling factor. This representation captures the joint
contribution of both factors.

\textbf{Rank-channel alignment.}
Jointly permuting rows of $A_s$ and corresponding columns of $B_s$
leaves $B_sA_s$ unchanged; identically indexed channels therefore
need not correspond across independently trained experts. We compute
anchor--external similarity as
\begin{equation}
\begin{aligned}
\operatorname{similarity}(q,q';s)
&=
\frac{1+\cos(U_{0,q},U_{s,q'})}{2}\\
&=
\frac{
1+\cos(a_{0,q},a_{s,q'})
\cos(b_{0,q},b_{s,q'})
}{2},
\end{aligned}
\end{equation}
where the Frobenius-space cosine factorizes into vector cosines,
avoiding explicit rank-one matrix construction. For each external
expert, greedy one-to-one matching iteratively selects the
highest-similarity unmatched pair $(q,q')$, yielding a bijection
$\sigma_s:\{1,\ldots,r\}\rightarrow\{1,\ldots,r\}$ with
$\sigma_0(q)=q$. The aligned factors and updates are
\begin{equation}
\begin{aligned}
\bar a_{s,q}&=a_{s,\sigma_s(q)},\\
\bar b_{s,q}&=b_{s,\sigma_s(q)},\\
\bar U_{s,q}&=\bar b_{s,q}\bar a_{s,q}.
\end{aligned}
\end{equation}
This establishes geometric correspondence, not semantic equivalence.

\textbf{Channel conflict measurement.}
Unlike ACCP's anchor--external comparisons, CSAP also considers
interference among external experts, since updates individually
compatible with the anchor may still conflict during joint fusion.
Let $\mathcal{E}=\{(i,j)\mid 0\leq i<j\leq N-1\}$ denote all
unordered expert pairs. Element-wise sign disagreement is
\begin{equation}
\begin{aligned}
\operatorname{opp}(u,v)
&=
\frac{1}{|\Omega(u,v)|}
\sum_{t\in\Omega(u,v)}\mathbf{1}[u_tv_t<0],\\
\Omega(u,v)
&=
\{t\mid |u_t|+|v_t|>0\},
\end{aligned}
\end{equation}
where $\operatorname{opp}(u,v)=0$ if $\Omega(u,v)$ is empty.
For each aligned channel $q$, we compute the sign conflict
$S_{ij,q}$ for each expert pair $(i,j)$ and the log-magnitude
$\nu_{s,q}$ for each expert $s$.
\begin{equation}
\begin{aligned}
S_{ij,q}
&=
\frac{1}{2}\left[
\operatorname{opp}(\bar a_{i,q},\bar a_{j,q})
+
\operatorname{opp}(\bar b_{i,q},\bar b_{j,q})
\right],\\
\nu_{s,q}
&=
\log\left(\|\bar U_{s,q}\|_F+\varepsilon\right)\\
&=
\log\left(
\|\bar a_{s,q}\|_2\|\bar b_{s,q}\|_2+\varepsilon
\right).
\end{aligned}
\end{equation}
The composite channel conflict score combines rank-one directional
discrepancy, factor-level sign disagreement, and magnitude dispersion:
\begin{equation}
\begin{aligned}
C_q
&=
\frac{\lambda_{\mathrm d}}{2|\mathcal E|}
\sum_{(i,j)\in\mathcal E}
\left[1-\cos(\bar U_{i,q},\bar U_{j,q})\right]\\
&\quad+
\frac{\lambda_{\mathrm s}}{|\mathcal E|}
\sum_{(i,j)\in\mathcal E}S_{ij,q}
+
\lambda_{\mathrm r}
\tanh\left(\operatorname{Std}_{s}[\nu_{s,q}]\right),
\end{aligned}
\end{equation}
where $\operatorname{Std}_s$ is computed over all experts,
including the anchor ($s=0,\ldots,N-1$). The coefficients
$\lambda_{\mathrm d}$, $\lambda_{\mathrm s}$, and
$\lambda_{\mathrm r}$ weight the three terms. The magnitude term penalizes variation across
experts rather than the absolute magnitude of an individual update.
A lower $C_q$ indicates greater relative geometric compatibility
under the aligned LoRA parameterizations.

\textbf{Shared--anchor partition.}
Given a shared-channel budget $K\in\{0,\ldots,r\}$, CSAP selects
the $K$ lowest-conflict channels as the shared set and retains the
remaining channels in the anchor-preserved set:
\begin{equation}
\begin{aligned}
\mathcal{S}
&=
\operatorname{TopK}_{\mathrm{lowest}}
\left(\{C_q\}_{q=1}^{r}\right),\\
\mathcal{R}
&=
\{1,\ldots,r\}\setminus\mathcal{S}.
\end{aligned}
\end{equation}
Here, $\operatorname{TopK}_{\mathrm{lowest}}$ returns the indices of
the $K$ smallest conflict scores. CSAP determines a separate partition
$(\mathcal S_{\ell,k},\mathcal R_{\ell,k})$ for each LoRA module.
These partitions remain fixed throughout target-side adaptation. The boundary cases $K=0$ and $K=r$
correspond to no and full channel sharing, respectively. The partition
reflects relative geometric compatibility rather than guaranteed
functional or semantic equivalence.

\subsubsection{Factor-wise Fusion within Shared Channels}

Let $\pi_{\ell,s}^A$ and $\pi_{\ell,s}^B$ denote the fusion
coefficients of expert $M_s$ at layer $\ell$. Projection sites
within a layer share these coefficients but have separate channel
partitions. We omit $\ell$ and $k$ below. Fusion is restricted
to $\mathcal S$, and channels in $\mathcal R$ retain the anchor
factors.
\begin{equation}
\begin{aligned}
\widetilde a_q
&=
\begin{cases}
\displaystyle\sum_{s=0}^{N-1}\pi_s^A\bar a_{s,q},
& q\in\mathcal{S},\\[4pt]
a_{0,q},&q\in\mathcal{R},
\end{cases}\\
\widetilde b_q
&=
\begin{cases}
\displaystyle\sum_{s=0}^{N-1}\pi_s^B\bar b_{s,q},
& q\in\mathcal{S},\\[4pt]
b_{0,q},&q\in\mathcal{R}.
\end{cases}
\end{aligned}
\end{equation}
The resulting effective LoRA update is
\begin{equation}
\begin{aligned}
\Delta W_{\mathrm{merge}}
&=
\alpha_{\mathrm L}\widetilde B\widetilde A\\
&=
\alpha_{\mathrm L}
\left(
\sum_{q\in\mathcal{S}}\widetilde b_q\widetilde a_q
+
\sum_{q\in\mathcal{R}}b_{0,q}a_{0,q}
\right).
\end{aligned}
\end{equation}
Because $A$ and $B$ are fused separately, each shared rank-one
component can contain cross-expert factor combinations rather than
only the original rank-one updates. These interactions are confined
to $\mathcal{S}$, while every anchor component in $\mathcal{R}$ is
retained exactly at the parameter level. We attach the modality projectors required by $m_{\mathrm{tar}}$
to the merged model to obtain $M_{\mathrm{init}}$. This model
initializes target-side adaptation (Sec.~\ref{sec:TTA}).

\subsection{Target-Adaptive Knowledge Integration}
\label{sec:TTA}

Because ACCP and CSAP rely solely on static parameter geometry, we employ a lightweight Dual-Level Test-Time Adaptation (Dual TTA) module to align the merged model with the unlabeled target distribution at deployment. At step $t$, the causal buffer $\mathcal B_t$ contains the current
input $u_t$ and previously observed unlabeled target inputs.
Before predicting $\hat y_t$, Dual TTA first refines the fusion
coefficients for the shared channels and then adjusts the RMSNorm scales. The module-specific partitions
$\{(\mathcal S_{\ell,k},\mathcal R_{\ell,k})\}_{\ell,k}$,
the original expert LoRA factors, and the inherited projectors
remain fixed. Neither source data nor target labels are required.

\textbf{Level 1: Shared-channel coefficient refinement.} Starting from the ACCP priors $\boldsymbol{\pi}^{A,(0)}$ and
$\boldsymbol{\pi}^{B,(0)}$, Level~1 refines expert contributions
only within the shared channels $\mathcal S$~\citep{14yangadamerging}. For each layer $\ell$ and factor $p \in \{A,B\}$, source weights $\pi_{\ell,s}^p = \operatorname{softmax}_s(\xi_{\ell,s}^p)$ are parameterized via learnable logits $\xi_{\ell,s}^p$ initialized such that $\pi_{\ell,s}^{p,(0)} = \pi_s^{p,(0)}$. Let $\boldsymbol{\pi}$ and $\boldsymbol{\pi}^{(0)}$ denote
the current and initial coefficients, respectively, stacked in
the same order over $(\ell,p,s)$. With all other parameters fixed, we jointly optimize the fusion logits by minimizing

\begin{equation}
\begin{aligned}
\mathcal{L}_{\mathrm{coeff}}
&=
\mathcal{L}_{\mathrm{pred}}
(\mathcal{B}_t;\boldsymbol{\pi})\\
&+
\lambda_{\mathrm{stay}}
\left\|\boldsymbol{\pi}-\boldsymbol{\pi}^{(0)}\right\|_2^2\\
&\quad+
\lambda_{\mathrm{ref}}\,
\overline{D}_{\mathrm{SKL}}
(p_{\boldsymbol{\pi}},p_{\mathrm{ref}}),\\
\end{aligned}
\end{equation}

where $\mathcal{L}_{\mathrm{pred}} = \lambda_{\mathrm{ent}}\mathcal{L}_{\mathrm{ent}} + \lambda_{\mathrm{dist}}\mathcal{L}_{\mathrm{dist}} + \lambda_{\mathrm{cons}}\mathcal{L}_{\mathrm{cons}}$ combines standard unlabeled prediction signals over $\mathcal{B}_t$, including entropy minimization, buffer-level class-distribution regularization, and weak-augmentation consistency (disabled if weight is zero). To prevent destructive drift on small buffers, the $\ell_2$ term anchors $\boldsymbol{\pi}$ to the ACCP prior $\boldsymbol{\pi}^{(0)}$. For each $x\in\mathcal B_t$, $p_{\boldsymbol{\pi}}(\cdot\mid x)$
denotes the prediction under the current fusion coefficients.
We use $p_{\mathrm{ref}}(\cdot\mid x)=p_{M_{\mathrm{init}}}(\cdot\mid x)$
as a fixed reference for the same input and modality configuration.
The term $\overline D_{\mathrm{SKL}}$ averages the symmetric KL
divergence $\tfrac12[D_{\mathrm{KL}}(p\Vert q)+D_{\mathrm{KL}}(q\Vert p)]$
between these distributions over $\mathcal B_t$.

\textbf{Level 2: Normalization-scale calibration.} With $\boldsymbol{\pi}$ fixed at the values obtained in Level~1,
we update only the RMSNorm scales $\boldsymbol{\gamma}_{\mathrm{RMS}}$
of the backbone~\citep{25zhangRSMnorm}, following normalization-based
TTA~\citep{wang2021tent,21niueata}. RMSNorm maintains no running
means or variances. Specifically, we adopt EATA's active sample selection~\citep{21niueata} to filter $\mathcal{B}_t$ into a reliable, non-redundant subset $\widetilde{\mathcal{B}}_t \subseteq \mathcal{B}_t$ (discarding high-entropy and prediction-redundant samples) and minimize the EATA-weighted prediction entropy $\mathcal{L}_{\mathrm{RMS}} = \sum_{x\in\widetilde{\mathcal{B}}_t} w(x) H(p_{\boldsymbol{\gamma}_{\mathrm{RMS}}}(\cdot\mid x))$, where $H(\cdot)$ denotes Shannon entropy. The two stages are optimized sequentially to reduce interference between updates. The LoRA factors in the preserved channels remain fixed.

\section{Experimental Setup}
\label{sec:experimental_setup}
\subsection{Datasets}
We evaluate CASA on three public depression benchmarks spanning distinct interaction protocols, languages, demographics, and modality availability: clinical interview, self-narration, and online questionnaire.

\textbf{AVEC 2014}~\citep{AVEC2014} is a German dataset with 150 Freeform interview samples with labels. Each recording contains audio and video. Audio is transcribed with iFlytek ASR to provide the text modality. 

\textbf{D-Vlog}~\citep{DVlog} consists of 961 self-recorded YouTube vlogs collected from 816 speakers (555 depressed and 406 non-depressed), providing synchronized video, audio, and derived speech transcripts.

\textbf{EATD}~\citep{EATD} is a Chinese online-questionnaire dataset collected via a mobile application from 162 student volunteers (30 depressed and 132 non-depressed). Each sample contains audio recordings and text transcripts of responses to three standardized questions, with no video modality available.

\emph{All non-English transcripts are translated into English via DeepL}~\citep{deepl2026}.

\subsection{Data Preprocessing and Augmentation}
\label{sec:dataprocess}
We strictly follow the official train--test partition of each dataset. Source experts are trained exclusively on their respective training splits, whereas post-hoc merging and Dual TTA access only unlabeled inputs from the target test split, strictly preventing any cross-split or speaker leakage. To accommodate context-length constraints and limited sample counts while preserving strict sample-level evaluation, we apply synchronized segmentation to D-Vlog and EATD:

\textbf{Long-sequence segmentation (D-Vlog).} Because many self-narration vlogs exceed the backbone's multimodal context window, each video and its aligned audio and text streams are partitioned synchronously into non-overlapping 3-minute segments. During training, segments inherit the label of their source video; during testing, each segment is inferred independently and aggregated back to the original sample level (Sec.~\ref{sec:eval_protocol}).

\textbf{Question-level segmentation (EATD).} Each EATD sample consists of paired text and audio responses to three prompts (positive, negative, and neutral). We treat each prompt response as an individual segment—inheriting the participant-level label during source training and undergoing segment-wise inference followed by sample-level aggregation at test time.

\subsection{Cross-Scenario Expert Pools}
\label{sec:expert_pools}
For source-expert construction, AVEC 2014 and D-Vlog provide all three modalities, allowing us to train experts for text ($T$), text--audio ($T+A$), and video ($V$), along with target-supervised multimodal upper bounds ($T+V$ and $T+A+V$). Because EATD lacks video, it supplies $T$ and $T+A$ experts only. Since textual information can be obtained directly from speech recordings without additional data collection, we consider text and audio jointly whenever speech is available. Therefore, to evaluate post-hoc collaboration under strict cross-scenario heterogeneity (distinct languages, demographics, and interaction protocols), each merging pool assembles three experts covering $(T, T+A, V)$ drawn from \emph{three distinct datasets} with no dataset repeated. Given that EATD lacks the $V$ modality, $V$ must originate from either AVEC 2014 or D-Vlog, while the remaining two datasets can be assigned to $(T, T+A)$ in two ways—yielding \emph{all} $2 \times 2 = 4$ exhaustive cross-scenario pools (P1--P4), summarized in Table~\ref{tab:pool_definition}. Across P1--P4, designating each of the three experts in turn as the target anchor produces $4 \times 3 = 12$ native-modality ($m_0$) configurations for capability-preservation evaluation. For modality-expansion evaluation, we exhaustively test every valid expanded input $m_+ \supset m_0$ that is both available in the target dataset and supported by the pool's source experts—yielding 8 configurations on AVEC 2014, 8 on D-Vlog, and 2 on EATD (since EATD lacks $V$, only its $T$ anchors in P1 and P2 can expand to $T+A$), totaling 18 expanded configurations.

\begin{table}[t]
\centering
\caption{Composition of the four exhaustive cross-scenario expert pools (P1--P4).
Each pool pairs three experts covering $(T, T+A, V)$ from distinct datasets.
Because EATD lacks the video ($V$) modality, exactly $2 \times 2 = 4$ valid
permutations exist, yielding 12 original ($m_0$) and 18 expanded ($m_+$) target configurations.}
\label{tab:pool_definition}

\footnotesize
\setlength{\tabcolsep}{4pt}
\renewcommand{\arraystretch}{1.18}

\begin{tabular}{@{}l|ccc|c@{}}
\toprule
Pool
& \makecell{$T$\\Expert}
& \makecell{$T+A$\\Expert}
& \makecell{$V$\\Expert}
& \makecell{Native /\\Expanded} \\
\midrule

P1 & EATD      & D-Vlog    & AVEC 2014 & 3 / 4 \\
P2 & EATD      & AVEC 2014 & D-Vlog    & 3 / 4 \\
P3 & D-Vlog    & EATD      & AVEC 2014 & 3 / 5 \\
P4 & AVEC 2014 & EATD      & D-Vlog    & 3 / 5 \\

\midrule
\textbf{Total}
& \multicolumn{3}{c|}{4 cross-scenario pools}
& \textbf{12 / 18} \\
\bottomrule
\end{tabular}
\end{table}
\subsection{Implementation Details}
\label{sec:impl_details}
\textbf{Backbone and LoRA configuration.} All experts share a pretrained Mistral-7B~\citep{jiang2023mistral7b} language backbone paired with modality encoders and projectors ($P^a$ for audio, $P^v$ for video; frozen in subsequent experiments).

Each source expert is fine-tuned independently on its local training split with an identical LoRA configuration: rank $r=64$, LoRA alpha $\alpha=16$ (effective scaling factor $\alpha_{\mathrm{L}} = \alpha\\/r = 0.25$), and dropout $0.05$. We applied LoRA to the query and value projections (q\_proj and v\_proj) in all 32 Transformer layers. All experiments are conducted on a
single NVIDIA A800 GPU.

\textbf{Online Dual TTA protocol.} At deployment, Dual TTA operates strictly online over the unlabeled target test stream with a causal sliding buffer of size $\vert{}\mathcal{B}_t\vert{} \le 8$ (accessing only the current sample and up to 7 prior unlabeled samples; ground-truth labels are never exposed). For each step, Level 1 updates the shared-channel fusion coefficients for 2 gradient steps (learning rate $5\times 10^{-3}$), followed by Level 2 updating the backbone's RMSNorm scaling parameters for 1 step (learning rate $1\times 10^{-4}$). Each target scenario and input-modality configuration is adapted independently from its static merged initialization to prevent state carryover across evaluations.

\begin{table*}[t]
\centering
\caption{Comparison with representative model merging methods
across four expert pools and twelve target configurations.
Results are reported as sample-level Macro-F1.
Bold indicates the best result in each configuration,
including ties. The last row reports the unweighted mean
across all configurations.}
\label{tab:merging_comparison}

\footnotesize
\setlength{\tabcolsep}{2.6pt}
\renewcommand{\arraystretch}{1.38}
\setlength{\aboverulesep}{0pt}
\setlength{\belowrulesep}{0pt}

\resizebox{\textwidth}{!}{%
\begin{tabular}{@{}llll|*{6}{c}>{\columncolor{black!9}}c}
\toprule
Pool
& \makecell{\rule{0pt}{1.14em}Anchor\\Model\rule[-.52em]{0pt}{1em}}
& \makecell{External\\Model 1}
& \makecell{External\\Model 2}
& \makecell{Original\\Anchor}
& TIES
& DARE-TIES
& KnOTS
& ModelCompose
& AdaMerging
& \makecell{CASA\\(Ours)} \\
\midrule

P1
& T (EATD)
& T+A (D-Vlog)
& V (AVEC)
& \textbf{0.6238}
& 0.4983 & 0.4983 & 0.5143
& 0.5396 & 0.5578 & \textbf{0.6238} \\

& T+A (D-Vlog)
& T (EATD)
& V (AVEC)
& 0.8742
& 0.8747 & 0.8690 & 0.8752
& 0.8761 & 0.8820 & \textbf{0.8969} \\

& V (AVEC)
& T (EATD)
& T+A (D-Vlog)
& 0.6073
& 0.4762 & 0.4544 & 0.5251
& 0.5716 & 0.5098 & \textbf{0.6124} \\
\midrule

P2
& T (EATD)
& T+A (AVEC)
& V (D-Vlog)
& \textbf{0.6238}
& 0.5993 & 0.5775 & 0.5062
& 0.5310 & 0.5775 & \textbf{0.6238} \\

& T+A (AVEC)
& T (EATD)
& V (D-Vlog)
& 0.5895
& 0.4048 & 0.4048 & 0.4624
& 0.4048 & 0.4048 & \textbf{0.6779} \\

& V (D-Vlog)
& T (EATD)
& T+A (AVEC)
& 0.4823
& 0.3537 & 0.3537 & 0.3537
& 0.3537 & 0.3537 & \textbf{0.5406} \\
\midrule

P3
& T (D-Vlog)
& T+A (EATD)
& V (AVEC)
& 0.8891
& 0.8886 & 0.8938 & 0.7891
& 0.7142 & 0.7238 & \textbf{0.9206} \\

& T+A (EATD)
& T (D-Vlog)
& V (AVEC)
& \textbf{0.4626}
& 0.4589 & 0.4589 & 0.4589
& \textbf{0.4626} & \textbf{0.4626}
& \textbf{0.4626} \\

& V (AVEC)
& T (D-Vlog)
& T+A (EATD)
& 0.6073
& 0.4165 & 0.4544 & 0.5758
& \textbf{0.6305} & 0.5544 & 0.6073 \\
\midrule

P4
& T (AVEC)
& T+A (EATD)
& V (D-Vlog)
& 0.4652
& 0.4900 & 0.4900 & 0.4900
& 0.4900 & 0.4900 & \textbf{0.5226} \\

& T+A (EATD)
& T (AVEC)
& V (D-Vlog)
& 0.4626
& 0.4626 & 0.4626 & 0.4626
& 0.4626 & 0.4626 & \textbf{0.5390} \\

& V (D-Vlog)
& T (AVEC)
& T+A (EATD)
& 0.4823
& 0.3537 & 0.3537 & 0.3537
& 0.3537 & 0.3537 & \textbf{0.5555} \\
\midrule

\multicolumn{4}{@{}l|}{\textbf{Unweighted Mean}}
& 0.5975
& 0.5231
& 0.5226
& 0.5306
& 0.5325
& 0.5277
& \textbf{0.6319} \\

\bottomrule
\end{tabular}%
}

\par\smallskip
\parbox{\textwidth}{%
\footnotesize
\textit{Note:}
P1--P4 denote expert pools, specified by the
source datasets for $(T,T+A,V)$:
P1=(EATD, D-Vlog, AVEC);
P2=(EATD, AVEC, D-Vlog);
P3=(D-Vlog, EATD, AVEC);
P4=(AVEC, EATD, D-Vlog).
Evaluation sample IDs, labels, and target data-stream hashes
are identical across methods within each configuration.
}

\end{table*}

\subsection{Evaluation Protocol}
\label{sec:eval_protocol}
All methods are evaluated on the official test partition of each dataset and
are compared using the same target samples and input-modality configurations.

For D-Vlog, segment-level predictions from the same original video are
aggregated by majority voting. For EATD, the predictions from the three
question responses of the same sample are also aggregated by majority voting.
In case of a tie, we average the predicted class probability
distributions across all segments of the sample and apply the same
decision threshold to the resulting probability of depression to
determine the final class.

All results are reported at the original sample level using macro-averaged
F1 score as evaluation metric.

\section{Results and Analysis}
\label{sec:results_analysis}
We organize our empirical evaluation along a three-stage progression: (i) establishing overall effectiveness on native-modality preservation against representative model-merging and test-time adaptation (TTA) baselines (Sec.~\ref{sec:native_preservation}); (ii) verifying whether post-hoc merging can expand an anchor model to unseen modalities without target supervision (Sec.~\ref{sec:modality_extension}); and (iii) dissecting \emph{why} CASA works through component ablations, anchor-only TTA controls, controlled conflict-injection experiments, and mechanism-level analyses of ACCP and CSAP (Secs.~\ref{sec:ablation}--\ref{sec:csap_channel_selection}).

\subsection{Preservation of Native Recognition Capabilities}
\label{sec:native_preservation}
\subsubsection{Comparison with Representative Model Merging Methods}

To evaluate whether model merging preserves and improves the original
recognition capability of the target model, we compare CASA with
five representative methods: TIES-Merging~\citep{yadav2023ties},
DARE-TIES~\citep{22yulanguage}, KnOTS~\citep{stoica2025knots},
ModelCompose~\citep{chen2024modelcompose}, and AdaMerging~\citep{14yangadamerging}.
The evaluation covers four expert pools and twelve target configurations.
For each configuration, all methods use identical evaluation sample IDs,
ground-truth labels, and target data streams, with matching stream hashes.
Performance is measured using sample-level Macro-F1.

As shown in Table~\ref{tab:merging_comparison}, CASA achieves the
highest average Macro-F1 of 0.6319, and other merging baselines suffer negative transfer across heterogeneous scenarios, dropping mean Macro-F1 by 0.0650 to 0.0749 below the unmerged anchor (0.5975). CASA improves the original anchor in eight configurations and
preserves its performance in the remaining four, without negative
transfer in Macro-F1. It achieves the best performance in eleven
configurations, including three ties.

The improvements are particularly evident in several target settings.
On AVEC 2014 T+A (P2), CASA boosts Macro-F1 from 0.5895 to 0.6779 (+0.0884), whereas every competing method degrades sharply (at best 0.4624 with KnOTS). On D-Vlog V (P4), CASA elevates performance from 0.4823 to 0.5555 while all five baselines collapse to 0.3537. The sole case where a baseline exceeds CASA is AVEC 2014 V (P3), where ModelCompose reaches 0.6305 while CASA safely preserves the anchor score (0.6073). These results demonstrate the effectiveness
of selective cross-source knowledge fusion in preserving and
enhancing target recognition capabilities. 

Note that Table~\ref{tab:merging_comparison} evaluates the complete CASA pipeline. We next test whether coupling standard merging with TTA suffices, and later isolate the static merging modules (ACCP and CSAP) in Sec.~\ref{sec:ablation}.

\begin{figure*}[t]
    \centering
    \includegraphics[width=\textwidth]
    {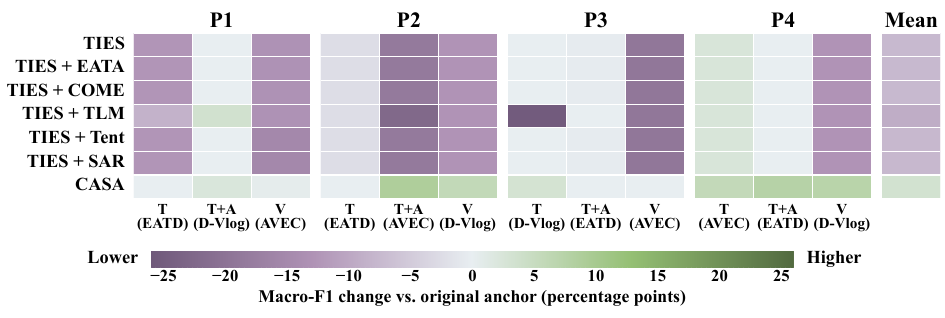}
    \caption{Change in sample-level Macro-F1 relative to the original anchor (percentage points) across expert pools P1--P4. Within each pool, each column specifies the target anchor by dataset and modality (T: text, A: audio, V: video; AVEC denotes AVEC 2014), with the remaining two experts serving as external sources. All TIES-based TTA variants are initialized from the corresponding TIES-merged model. Shading encodes performance gains (green), losses (purple), or no change (light gray). The Mean column shows the unweighted mean change over all 12 configurations. The color scale is centered at zero.}
    \label{fig:ties_tta_heatmap}
    \vspace{-0.3cm}
\end{figure*}

\subsubsection{Comparison with TIES-Based Test-Time Adaptation Methods}
To examine whether CASA's gains can be replicated simply by appending off-the-shelf test-time adaptation to a standard merged model, we compare CASA against TIES-Merging paired with five representative TTA baselines: EATA~\citep{21niueata}, COME~\citep{23zhangcome}, TLM~\citep{24hutlm}, Tent~\citep{wang2021tent}, and SAR~\citep{niu2023towards}. All TIES-based variants start from the corresponding TIES-merged checkpoint, and all methods are evaluated across the same 12 target configurations using sample-level Macro-F1.

As illustrated in Fig.~\ref{fig:ties_tta_heatmap}, all TIES-based baselines suffer pervasive performance degradation relative to the original anchor, manifested as persistent vertical purple bands across multiple configurations. In particular, severe losses on AVEC 2014 (T+A) in P2, D-Vlog (V) in P2 and P4, and AVEC 2014 (V) in P1 and P3 persist regardless of which TTA strategy is applied, whereas CASA achieves clear positive transfer or exact preservation in each of these settings. Breaking down individual TTA methods clarifies why post-hoc adaptation alone falls short: EATA and COME remain visually indistinguishable from unadapted TIES across all 12 configurations, while Tent and SAR likewise fail to recover the degraded anchor performance (showing no gains over TIES and slight further degradation on AVEC 2014 V in P1). Although TLM attains a stronger localized gain than CASA on D-Vlog (T+A) in P1, it suffers a severe collapse on D-Vlog (T) in P3 (the darkest purple cell in Fig.~\ref{fig:ties_tta_heatmap}), underscoring the instability of aggressive unsupervised updates on an interference-corrupted initialization. In stark contrast, the CASA row consists exclusively of neutral and green cells, delivering consistent anchor preservation with zero negative transfer alongside broad positive gains across all evaluated configurations.

\begin{table*}[t]
\centering
\caption{Joint evaluation of original-modality preservation and
multimodal capability expansion across 3 different scenarios: AVEC, D-Vlog, and EATD. The \emph{Supervised Expert} is trained on labeled target-domain data
for the corresponding expanded modality combination.
Results are reported as sample-level Macro-F1.
Bold indicates the best result within each input configuration, 
including ties.}
\label{tab:modality_extension}
\footnotesize
\setlength{\tabcolsep}{2.5pt}
\renewcommand{\arraystretch}{1.42}
\setlength{\aboverulesep}{0pt}
\setlength{\belowrulesep}{0pt}

\resizebox{\textwidth}{!}{%
\begin{tabular}{
@{}lllll|
cc>{\columncolor{black!9}}c|
c>{\columncolor{black!9}}cc@{}
}
\toprule

\textbf{Scenario}
& Pool
& \makecell{Anchor\\Model}
& \makecell{External\\Model 1}
& \makecell{External\\Model 2}
& \makecell{\rule{0pt}{1.15em}Original\\Modality\\
  Input ($m_0$)\rule[-.54em]{0pt}{1em}}
& \makecell{Original\\Anchor}
& \makecell{CASA\\(Ours)}
& \makecell{Expanded\\Modality\\Input ($m_+$)}
& \makecell{CASA\\(Ours)}
& \makecell{Supervised\\Expert} \\
\midrule


\multirow{8}{*}{Interview}
& \multirow{2}{*}{P1}
& \multirow{2}{*}{V (AVEC)}
& \multirow{2}{*}{T (EATD)}
& \multirow{2}{*}{T+A (D-Vlog)}
& $V$ & 0.6073 & \textbf{0.6124}
& $V+T$ & \textbf{0.4945} & 0.4626 \\

& & & &
& $V$ & 0.6073 & \textbf{0.6124}
& $V+T+A$ & 0.4799 & \textbf{0.5659} \\

\cmidrule{2-11}

& P2
& T+A (AVEC)
& T (EATD)
& V (D-Vlog)
& $T+A$ & 0.5895 & \textbf{0.6779}
& $T+A+V$ & \textbf{0.5833} & 0.5659 \\

\cmidrule{2-11}

& \multirow{2}{*}{P3}
& \multirow{2}{*}{V (AVEC)}
& \multirow{2}{*}{T (D-Vlog)}
& \multirow{2}{*}{T+A (EATD)}
& $V$ & \textbf{0.6073} & \textbf{0.6073}
& $V+T$ & \textbf{0.4945} & 0.4626 \\

& & & &
& $V$ & \textbf{0.6073} & \textbf{0.6073}
& $V+T+A$ & 0.4945 & \textbf{0.5659} \\

\cmidrule{2-11}

& \multirow{3}{*}{P4}
& \multirow{3}{*}{T (AVEC)}
& \multirow{3}{*}{T+A (EATD)}
& \multirow{3}{*}{V (D-Vlog)}
& $T$ & 0.4652 & \textbf{0.5226}
& $T+A$ & 0.4286 & \textbf{0.5895} \\

& & & &
& $T$ & 0.4652 & \textbf{0.5226}
& $T+V$ & 0.4485 & \textbf{0.4626} \\

& & & &
& $T$ & 0.4652 & \textbf{0.5226}
& $T+A+V$ & 0.3929 & \textbf{0.5659} \\

\midrule


\multirow{8}{*}{Self-narration}
& P1
& T+A (D-Vlog)
& T (EATD)
& V (AVEC)
& $T+A$ & 0.8742 & \textbf{0.8969}
& $T+A+V$ & 0.9136 & \textbf{0.9414} \\

\cmidrule{2-11}

& \multirow{2}{*}{P2}
& \multirow{2}{*}{V (D-Vlog)}
& \multirow{2}{*}{T (EATD)}
& \multirow{2}{*}{T+A (AVEC)}
& $V$ & 0.4823 & \textbf{0.5406}
& $V+T$ & \textbf{0.8601} & 0.8332 \\

& & & &
& $V$ & 0.4823 & \textbf{0.5406}
& $V+T+A$ & 0.8872 & \textbf{0.9414} \\

\cmidrule{2-11}

& \multirow{3}{*}{P3}
& \multirow{3}{*}{T (D-Vlog)}
& \multirow{3}{*}{T+A (EATD)}
& \multirow{3}{*}{V (AVEC)}
& $T$ & 0.8891 & \textbf{0.9206}
& $T+A$ & \textbf{0.9206} & 0.8742 \\

& & & &
& $T$ & 0.8891 & \textbf{0.9206}
& $T+V$ & \textbf{0.9308} & 0.8332 \\

& & & &
& $T$ & 0.8891 & \textbf{0.9206}
& $T+A+V$ & 0.9256 & \textbf{0.9414} \\

\cmidrule{2-11}

& \multirow{2}{*}{P4}
& \multirow{2}{*}{V (D-Vlog)}
& \multirow{2}{*}{T (AVEC)}
& \multirow{2}{*}{T+A (EATD)}
& $V$ & 0.4823 & \textbf{0.5555}
& $V+T$ & \textbf{0.8494} & 0.8332 \\

& & & &
& $V$ & 0.4823 & \textbf{0.5555}
& $V+T+A$ & 0.8816 & \textbf{0.9414} \\

\midrule


\multirow{2}{*}{Questionnaire}
& P1
& T (EATD)
& T+A (D-Vlog)
& V (AVEC)
& $T$ & \textbf{0.6238} & \textbf{0.6238}
& $T+A$ & \textbf{0.5827} & 0.4626 \\

\cmidrule{2-11}

& P2
& T (EATD)
& T+A (AVEC)
& V (D-Vlog)
& $T$ & \textbf{0.6238} & \textbf{0.6238}
& $T+A$ & \textbf{0.5223} & 0.4626 \\

\midrule


\multicolumn{5}{@{}l|}{\textbf{Unweighted Mean (18 configs)}}
& -- & -- & -- & --
& 0.6717 & \textbf{0.6836} \\

\bottomrule
\end{tabular}%
}

\par\smallskip
\parbox{\textwidth}{%
\footnotesize
\textit{Note.}
T, A, and V denote text, audio, and video.
P1--P4 denote the four expert pools.
Each model is labeled by its training modalities and dataset.
CASA adapts independently to each input configuration
using unlabeled target data.}
\end{table*}

\begin{table*}[t]
\centering
\caption{Ablation of ACCP, CSAP, and dual-level TTA
across four expert pools and twelve target configurations.
Results are reported as sample-level Macro-F1.
Bold indicates the best result in each configuration, including ties.
Rows with identical results across all methods are not highlighted.
The last row reports the unweighted mean.}
\label{tab:ablation}

\footnotesize
\setlength{\tabcolsep}{2.6pt}
\renewcommand{\arraystretch}{1.38}
\setlength{\aboverulesep}{0pt}
\setlength{\belowrulesep}{0pt}

\resizebox{\textwidth}{!}{%
\begin{tabular}{@{}llll|*{6}{c}>{\columncolor{black!9}}c}
\toprule

Pool
& \makecell{\rule{0pt}{1.14em}Anchor\\Model\rule[-.52em]{0pt}{1em}}
& \makecell{External\\Model 1}
& \makecell{External\\Model 2}
& \makecell{Original\\Anchor}
& AvgMerge
& \makecell{AvgMerge\\+ Dual TTA}
& \makecell{AvgMerge\\+ ACCP}
& \makecell{AvgMerge\\+ CSAP}
& \makecell{AvgMerge\\+ ACCP + CSAP}
& \makecell{CASA\\(Ours)} \\
\midrule


P1 & T (EATD) & T+A (D-Vlog) & V (AVEC)
& \textbf{0.6238} & 0.5578 & 0.5675
& \textbf{0.6238} & \textbf{0.6238}
& \textbf{0.6238} & \textbf{0.6238} \\

& T+A (D-Vlog) & T (EATD) & V (AVEC)
& 0.8742 & 0.8747 & 0.8804
& 0.8799 & 0.8804
& \textbf{0.8969} & \textbf{0.8969} \\

& V (AVEC) & T (EATD) & T+A (D-Vlog)
& 0.6073 & 0.4544 & \textbf{0.6400}
& 0.5942 & 0.5758
& 0.6073 & 0.6124 \\

\midrule


P2 & T (EATD) & T+A (AVEC) & V (D-Vlog)
& \textbf{0.6238} & 0.5310 & 0.5675
& \textbf{0.6238} & \textbf{0.6238}
& \textbf{0.6238} & \textbf{0.6238} \\

& T+A (AVEC) & T (EATD) & V (D-Vlog)
& 0.5895 & 0.4048 & 0.4048
& 0.5251 & 0.5833
& \textbf{0.6795} & 0.6779 \\

& V (D-Vlog) & T (EATD) & T+A (AVEC)
& 0.4823 & 0.3537 & 0.5112
& 0.4292 & 0.4486
& 0.5200 & \textbf{0.5406} \\

\midrule


P3 & T (D-Vlog) & T+A (EATD) & V (AVEC)
& 0.8891 & 0.5864 & 0.8524
& 0.9098 & 0.9098
& \textbf{0.9206} & \textbf{0.9206} \\

& T+A (EATD) & T (D-Vlog) & V (AVEC)
& 0.4626 & 0.4626 & 0.4626
& 0.4626 & 0.4626
& 0.4626 & 0.4626 \\

& V (AVEC) & T (D-Vlog) & T+A (EATD)
& 0.6073 & 0.5974 & 0.5974
& 0.5942 & 0.5758
& \textbf{0.6305} & 0.6073 \\

\midrule


P4 & T (AVEC) & T+A (EATD) & V (D-Vlog)
& 0.4652 & 0.4900 & 0.4900
& 0.5226 & \textbf{0.5331}
& 0.4945 & 0.5226 \\

& T+A (EATD) & T (AVEC) & V (D-Vlog)
& 0.4626 & 0.4626 & 0.4626
& 0.4626 & 0.4626
& 0.4626 & \textbf{0.5390} \\

& V (D-Vlog) & T (AVEC) & T+A (EATD)
& 0.4823 & 0.3665 & \textbf{0.5677}
& 0.4308 & 0.5235
& 0.5366 & 0.5555 \\

\midrule


\multicolumn{4}{@{}l|}{\textbf{Unweighted Mean}}
& 0.5975
& 0.5118
& 0.5837
& 0.5882
& 0.6003
& 0.6216
& \textbf{0.6319} \\

\bottomrule
\end{tabular}%
}

\par\smallskip
\parbox{\textwidth}{%
\footnotesize
\raggedright
\textit{Note.}
T, A, and V denote text, audio, and video, respectively.
Each model's training dataset appears in parentheses.
All variants are evaluated using the anchor's original
modalities $m_0$.
AvgMerge assigns equal weights to the three experts.
A plus sign in a method header indicates a component enabled
relative to this baseline.
CASA combines ACCP, CSAP, and Dual TTA.
}
\end{table*}

\subsection{Multimodal Capability Expansion}
\label{sec:modality_extension}
Having established reliable native-modality preservation, we next examine whether CASA can extend an existing anchor to newly available modalities without target labels. Table~\ref{tab:modality_extension} jointly evaluates native-input ($m_0$) preservation alongside expanded-input ($m_+$) recognition across 18 modality-expansion configurations spanning AVEC 2014, D-Vlog, and EATD, comparing unsupervised CASA against dedicated multimodal models trained with full target-domain supervision.

Across all 18 expanded-modality configurations, CASA achieves
a mean Macro-F1 of 0.6717, compared with 0.6836 for dedicated models
trained with target-domain supervision. Despite an average gap of
only 1.19 percentage points (pp), CASA outperforms the corresponding
supervised model in 9 of the 18 configurations. Three key findings
emerge from Table~\ref{tab:modality_extension}.

First, adding modalities does not always improve Macro-F1, even under full target supervision. On AVEC 2014 (P1), the unimodal V anchor achieves 0.6073, whereas dedicated supervised V+T and V+T+A models drop to 0.4626 and 0.5659. Similarly, on EATD (P1), the dedicated T+A model (0.4626) trails the text anchor (0.6238). Thus, modality expansion must always be evaluated jointly with native-modality retention.

Second, when external modalities carry complementary signals, CASA unlocks substantial cross-modal gains without target labels. On D-Vlog, expanding V anchors to V+T boosts Macro-F1 from 0.5406 to 0.8601 (P2) and from 0.5555 to 0.8494 (P4), both surpassing the supervised V+T model (0.8332). On D-Vlog (P3), expanding T to T+V reaches 0.9308, exceeding both its native T score (0.9206) and the dedicated T+V baseline (0.8332). Notably, even on EATD (P1/P2), where supervised T+A training degrades to 0.4626, CASA sustains 0.5827 and 0.5223 under T+A while retaining 0.6238 on native T.

Nevertheless, the benefits are not universal. For instance, on
AVEC-P4, the dedicated T+A model improves upon the original
T anchor, whereas CASA does not achieve a similar gain. One possible explanation is a mismatch between the audio representations learned on EATD and those needed for AVEC 2014. Although CASA
mitigates conflicts among LoRA parameters, this does not guarantee
effective alignment of the transferred modality representations.

Overall, CASA preserves the capability of the original
model while enabling additional modality inputs, with clear
recognition improvements in several D-Vlog configurations.
These findings highlight both the potential and the remaining
challenges of post-hoc multimodal knowledge reuse.

\subsection{Ablation Study of CASA}
\label{sec:ablation}

\begin{figure}[t]
    \centering
    \includegraphics[width=0.9\columnwidth]
    {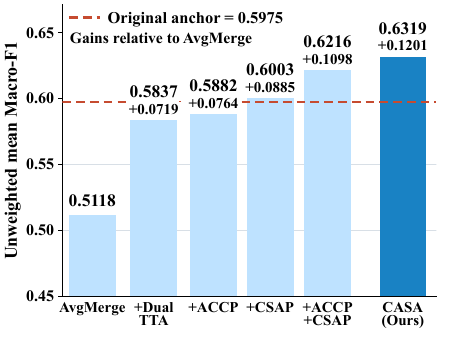}
    \caption{Ablation results of CASA across twelve target
    configurations. Bars show the unweighted mean Macro-F1
    and absolute gains over AvgMerge. The dashed line indicates
    the original anchor baseline. Each ``+'' denotes a component
    added to AvgMerge.}
    \label{fig:ablation_progression}
\end{figure}

To understand \emph{why} CASA outperforms existing baselines, we decompose the contributions of ACCP, CSAP, and Dual TTA starting from a naive average-merged baseline (\emph{AvgMerge}) across all 12 native-modality configurations (Table~\ref{tab:ablation}).

Table~\ref{tab:ablation} and Figure~\ref{fig:ablation_progression} show that the full model achieves the highest mean Macro-F1 among the tested variants. Naive average merging severely degrades the anchor from 0.5975 to 0.5118 (-0.0857). Applying Dual TTA alone to AvgMerge recovers performance to 0.5837, yet still falls below the unmerged anchor. This confirm adaptation alone cannot compensate for unmitigated parameter conflict. Introducing ACCP or CSAP individually lifts mean Macro-F1 to 0.5882 (+0.0764) and 0.6003 (+0.0885), respectively. Crucially, combining ACCP and CSAP outperformed either component alone on average,
achieving a mean Macro-F1 of 0.6216 without TTA and outperforming
both the original anchor and the best competing static merging
method in Table~\ref{tab:merging_comparison}. Adding Dual TTA on top of this low-conflict foundation yields a further +0.0103 gain to reach 0.6319.

The complementary effects of ACCP and CSAP are particularly evident
on AVEC 2014 T+A in P2. AvgMerge achieves a Macro-F1 of 0.4048.
Using ACCP or CSAP alone improves the score to 0.5251 and 0.5833,
respectively. Combining both modules further increases it to 0.6795.
Similarly, on D-Vlog V in P2, their combination achieves 0.5200,
outperforming both ACCP (0.4292) and CSAP (0.4486) alone.

The contribution of TTA is also configuration dependent.
Compared with ACCP+CSAP alone, the full model improves
D-Vlog V in P2 from 0.5200 to 0.5406 and EATD T+A in P4
from 0.4626 to 0.5390. However, TTA does not always provide
additional gains. For example, the static ACCP+CSAP variant
outperforms the full model on AVEC V in P3
(0.6305 vs. 0.6073). AvgMerge with Dual TTA also achieves
higher scores in a few configurations, despite its lower
overall average.

Overall, CASA achieves the highest average Macro-F1
and improves eight configurations while preserving the
original anchor performance in the remaining four.
These results support the joint use of factor-specific
conflict calibration, selective rank-channel sharing,
and lightweight target-side adaptation for reliable
cross-scenario model merging.

\subsection{Effect of Target-Side Adaptation}
\label{sec:anchor_only_tta}

\begin{figure}[t]
    \centering
    \includegraphics[width=0.88\columnwidth]
    {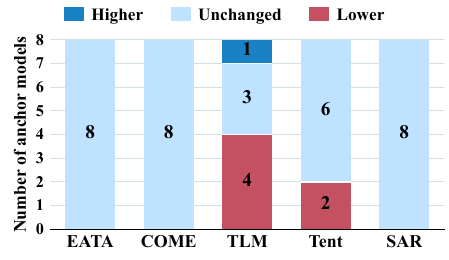}
    \caption{Outcome breakdown of test-time adaptation (TTA) applied directly to original anchors without model merging. Each stacked bar summarizes the same 8 unique anchor models: text, text--audio, and video models for AVEC 2014 and D-Vlog, and text and text--audio models for EATD. Segment counts indicate how many anchors achieved higher, unchanged, or lower sample-level Macro-F1 after adaptation.}
    \label{fig:anchor_only_tta}
\end{figure}

To disentangle the effects of unsupervised target-domain adaptation from cross-source knowledge fusion, we establish anchor-only TTA controls without introducing any external experts. Specifically, we apply EATA, COME, TLM, Tent, and SAR directly to each of the 8 unique anchor models across the three datasets, yielding a total of 40 method–anchor pairs.

As summarized in Fig.~\ref{fig:anchor_only_tta}, anchor-only TTA rarely yields gains: across all 40 comparisons, sample-level Macro-F1 improves in only 1 case, remains unchanged in 33, and degrades in 6. Specifically, EATA, COME, and SAR leave all 8 anchors completely unchanged; TLM improves only the D-Vlog text--audio anchor while degrading 4 others; and Tent degrades both video anchors while leaving the remaining 6 unchanged. Consequently, none of the five TTA methods provides reliable gains over the unmerged anchors. Together with Sec.~\ref{sec:ablation}, these controls confirm that CASA's improvements originate primarily from selective cross-expert knowledge transfer rather than unsupervised target-side adaptation alone.

\subsection{Parameter Conflict and Transferability}
\label{sec:conflict_transfer}
Having verified that cross-expert merging drives performance, we next test the foundational hypothesis underlying both ACCP and CSAP: whether geometric parameter conflict empirically tracks negative transfer risk. Across all 12 target configurations of 4 pools, we perform controlled single-layer injections of LoRA $A/B$ updates from each of the 2 external experts at layers $\{0, 8, 16, 24, 31\}$ with a fixed mixing coefficient of 0.15 and no TTA, yielding $12 \times 2 \times 5 = 120$ interventions. For each intervention, we compute the transfer gain $\Delta \mathrm{F1} = \mathrm{F1}_{\mathrm{inject}} - \mathrm{F1}_{\mathrm{control}}$ relative to the unmerged anchor.

\begin{table}[t]
\centering
\caption{Correlations between parameter conflict and transfer gains
across 120 controlled LoRA injections. Composite conflict (in bold)
combines directional, sign, and scale discrepancies across both LoRA
factors, while $A$- and $B$-factor conflicts are computed separately
for each factor.}
\label{tab:conflict_correlation}
\small
\setlength{\tabcolsep}{7pt}
\renewcommand{\arraystretch}{1.17}

\begin{tabular}{@{}lcc@{}}
\toprule
Conflict measure & Pearson $r$ & Spearman $\rho$ \\
\midrule
\textbf{Composite conflict}
& \textbf{-0.320} & \textbf{-0.227} \\
Direction conflict & -0.307 & -0.208 \\
Sign conflict & -0.299 & -0.239 \\
Scale difference & -0.225 & -0.183 \\
A-factor conflict & -0.189 & -0.229 \\
B-factor conflict & -0.318 & -0.199 \\
\bottomrule
\end{tabular}
\end{table}

Table~\ref{tab:conflict_correlation} shows consistent negative associations across all conflict metrics. Notably, the composite score achieves the strongest linear correlation with transfer gain (Pearson $r=-0.320$; Spearman $\rho=-0.227$), outperforming every individual term in Pearson $r$, while sign conflict yields the highest rank correlation ($\rho=-0.239$). Moreover, $A$- and $B$-factor conflicts display distinct correlation profiles ($r=-0.189$ vs.\ $-0.318$, whereas $\rho=-0.229$ vs.\ $-0.199$), empirically echoing the asymmetric conflict behavior that motivates ACCP.

\begin{figure}[t]
\centering
\includegraphics[width=0.98\linewidth]{
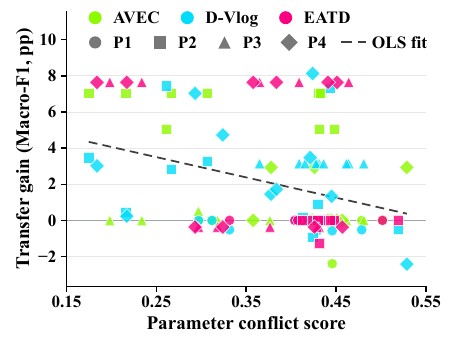}
\caption{Parameter conflict and transfer gain across 120 layer-wise
LoRA injections. Colors denote target datasets, while marker
shapes distinguish four expert pools (P1--P4). Each pool comprises
three experts whose source datasets are listed in the order
of text, text--audio, and video:
P1 = (EATD, D-Vlog, AVEC),
P2 = (EATD, AVEC, D-Vlog),
P3 = (D-Vlog, EATD, AVEC), and
P4 = (AVEC, EATD, D-Vlog).
Transfer gain is measured relative to the reference anchor
in Macro-F1 percentage points (pp). The dashed line shows
the pooled ordinary least-squares (OLS) fit.}
\label{fig:conflict_transfer_scatter}
\end{figure}

Fig.~\ref{fig:conflict_transfer_scatter} confirms this downward trend via the ordinary
least-squares (OLS) fit, while also revealing substantial scatter: positive transfer still occurs at elevated conflict levels. Treating these non-independent interventions as descriptive rather than strictly causal evidence, the findings explain why CASA uses conflict scores as \emph{soft priors and structural filters}, which subsequently are refined by Dual TTA, rather than hard deterministic predictors.

\begin{figure}[t]
    \centering
    \includegraphics[width=\columnwidth]
    {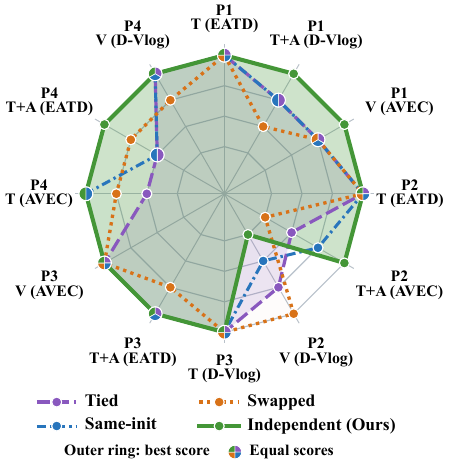}
    \caption{Per-configuration ranking of four LoRA $A$/$B$ fusion strategies by sample-level Macro-F1 across expert pools P1--P4. Each spoke identifies the target anchor by its input modalities---text (T), text--audio (T+A), or video (V)---and dataset in parentheses (AVEC denotes AVEC 2014), with the remaining two pool experts serving as external sources. The outermost ring denotes the highest score on each spoke, each inward step marks the next lower distinct score, and multicolored markers indicate ties.}
    \label{fig:accp_ab_radar}
\end{figure}

\subsection{Analysis of Factor-Specific Fusion Priors}
\label{sec:accp_ab_initialization}

To isolate whether ACCP's gains stem from factor-specific conflict calibration, rather than merely granting $A$ and $B$ separate optimization degrees of freedom during Dual TTA, We compare four variants that differ in how the fusion
coefficients for LoRA factors $A$ and $B$ are initialized
and updated during adaptation. Let $\pi^A$ and $\pi^B$
denote the corresponding ACCP priors, and let
$\bar{\pi}=(\pi^A+\pi^B)/2$ denote their element-wise mean.

\emph{Tied} initializes both factors with $\bar{\pi}$
and keep fixed for $A$ and
$B$ throughout adaptation.
\emph{Same-init} also initializes both factors with
$\bar{\pi}$ but allows their fusion coefficients to be
updated independently.
\emph{Swapped} initializes $A$ with $\pi^B$ and $B$
with $\pi^A$, followed by independent coefficient updates.
\emph{Independent} (CASA, Ours) initializes $A$ and $B$
with their respective priors $\pi^A$ and $\pi^B$ and
updates their fusion coefficients independently.
All other components and adaptation settings remain unchanged.

\begin{table*}[t]
\centering
\caption{Effect of rank-channel selection on sample-level Macro-F1.
Random selection is evaluated over five seeds per configuration.
Bold indicates the best score among the 3 strategies that share
25\% of the channels, using the mean for random selection.
Rows in which all 3 strategies tie are left
unhighlighted.}
\label{tab:csap_channel_selection}

\footnotesize
\setlength{\tabcolsep}{3pt}
\renewcommand{\arraystretch}{1.38}
\setlength{\aboverulesep}{0pt}
\setlength{\belowrulesep}{0pt}

\resizebox{\textwidth}{!}{%
\begin{tabular}{@{}llll|cccc>{\columncolor{black!9}}c}
\toprule

\multicolumn{4}{@{}c|}{Model configuration}
& \multicolumn{2}{c}{Boundary controls}
& \multicolumn{3}{c}{Fixed sharing budget (25\%)} \\

\cmidrule(r){1-4}
\cmidrule(lr){5-6}
\cmidrule(l){7-9}

Pool
& \makecell{\rule{0pt}{1.14em}Anchor\\Model\rule[-.52em]{0pt}{1em}}
& \makecell{External\\Model 1}
& \makecell{External\\Model 2}
& \makecell{No sharing\\(0\%)}
& \makecell{All channels\\(100\%)}
& Random
& \makecell{High\\conflict}
& \makecell{Low conflict\\(Ours)} \\
\midrule


P1 & T (EATD) & T+A (D-Vlog) & V (AVEC)
& 0.6238 & 0.6111
& $0.6238 \pm 0.0000$
& 0.6238 & 0.6238 \\

& T+A (D-Vlog) & T (EATD) & V (AVEC)
& 0.8742 & 0.8690
& $0.8900 \pm 0.0023$
& 0.8690 & \textbf{0.8969} \\

& V (AVEC) & T (EATD) & T+A (D-Vlog)
& 0.6073 & 0.5942
& $0.6073 \pm 0.0000$
& 0.6073 & \textbf{0.6124} \\

\midrule


P2 & T (EATD) & T+A (AVEC) & V (D-Vlog)
& 0.6238 & 0.5993
& $0.6238 \pm 0.0000$
& 0.6238 & 0.6238 \\

& T+A (AVEC) & T (EATD) & V (D-Vlog)
& 0.5895 & 0.5544
& $0.6599 \pm 0.0126$
& 0.6377 & \textbf{0.6779} \\

& V (D-Vlog) & T (EATD) & T+A (AVEC)
& 0.4823 & 0.5056
& $0.5274 \pm 0.0053$
& 0.4933 & \textbf{0.5406} \\

\midrule


P3 & T (D-Vlog) & T+A (EATD) & V (AVEC)
& 0.8891 & 0.9152
& $0.9206 \pm 0.0000$
& 0.9206 & 0.9206 \\

& T+A (EATD) & T (D-Vlog) & V (AVEC)
& 0.4626 & 0.4626
& $0.4626 \pm 0.0000$
& 0.4626 & 0.4626 \\

& V (AVEC) & T (D-Vlog) & T+A (EATD)
& 0.6073 & 0.5942
& $\mathbf{0.6119} \pm 0.0104$
& 0.5895 & 0.6073 \\

\midrule


P4 & T (AVEC) & T+A (EATD) & V (D-Vlog)
& 0.4652 & 0.5226
& $0.5170 \pm 0.0126$
& 0.4945 & \textbf{0.5226} \\

& T+A (EATD) & T (AVEC) & V (D-Vlog)
& 0.4626 & 0.4589
& $0.5284 \pm 0.0621$
& 0.4626 & \textbf{0.5390} \\

& V (D-Vlog) & T (AVEC) & T+A (EATD)
& 0.4823 & 0.5520
& $0.5456 \pm 0.0066$
& 0.5481 & \textbf{0.5555} \\

\midrule


\multicolumn{4}{@{}l|}{\textbf{Unweighted Mean}}
& 0.5975
& 0.6033
& 0.6265
& 0.6111
& \textbf{0.6319} \\

\bottomrule
\end{tabular}%
}

\par\smallskip
\parbox{\textwidth}{%
\footnotesize
\raggedright
\textit{Note.}
T, A, and V denote text, audio, and video, respectively.
Parentheses indicate each model's training dataset.
The final entry in the Random column averages only the 12
configuration-level means.
}

\end{table*}

Fig.~\ref{fig:accp_ab_radar} summarizes the per-configuration rankings of the four variants. \emph{Independent} dominates the outer ring, ranking first outright in 4 of the 12 configurations and sharing first place in 7 others (placing first in 11 of 12 settings overall). By contrast, untying the TTA updates alone has minimal impact: \emph{Same-init} and \emph{Tied} tie in 9 of the 12 configurations. Holding independent TTA updates constant (\emph{Independent} vs.\ \emph{Same-init}), matched factor-specific priors outperform the averaged prior in 4 settings, tie in 7, and trail in only 1. Reversing the priors (\emph{Swapped}) frequently falls to the inner rings---ranking last on D-Vlog (T+A) in P1, AVEC 2014 (T+A) in P2, and EATD (T+A) in P3---whereas \emph{Independent} is the sole winner on EATD (T+A) in P4 and ties for first in P3. The sole exception is D-Vlog (V) in P2, where \emph{Swapped} ranks first and \emph{Independent} ranks last. Together, these rank-level controls confirm that matching each LoRA factor to its own conflict-calibrated prior, rather than merely untying TTA optimization, drives ACCP's effectiveness.

\subsection{Analysis of Selective Channel Sharing}
\label{sec:csap_channel_selection}

Finally, we disentangle \emph{how many} channels are shared from \emph{which} channels are selected by comparing low-conflict (CSAP), random (averaged over 5 seeds), and high-conflict selection under an identical 25\% sharing budget, alongside boundary controls of no sharing (0\%) and full sharing (100\%) (Table~\ref{tab:csap_channel_selection}).

Table~\ref{tab:csap_channel_selection} reveals two complementary effects. First, restricting the sharing scope alone protects anchor representations: even random 25\% sharing (0.6265) outperforms full sharing (0.6033) by 2.32 percentage points (pp), confirming the value of anchor-preserved rank subspaces. Second, at the matched 25\% budget, conflict-guided selection produces a clear monotonic ordering. Low-conflict selection (0.6319) outperforms random selection by
0.54 pp and high-conflict selection (0.6111) by 2.08 pp, exceeding
the random mean in 7 of 12 configurations, tying in 4, and trailing
marginally only on AVEC 2014 V in P3 (0.6073 vs.\ 0.6119).
For example, on AVEC 2014 T+A in P2, low-conflict selection
achieves 0.6779, compared with 0.6599 for random selection,
0.6377 for high-conflict selection, and 0.5544 for full sharing.

While these aggregate results evaluate the selection policy holistically rather than attributing transfer value to individual rank channels, they confirm that both \emph{budgeted anchor preservation} and \emph{low-conflict channel targeting} contribute constructively to CSAP's performance.

\section{Discussion}
\label{sec:discussion}

\subsection{From Data Silos to Reciprocal Model-Level Knowledge Reuse}

Centralized training requires pooling data, whereas conventional federated learning (FL), such as FedAvg, keeps data local but requires coordinated multi-round training and parameter aggregation across sites~\citep{mcmahan2017fedavg}. CASA addresses a complementary setting: collaboration \emph{after independent model training}. Existing checkpoints serve as reusable sources of expertise, allowing institutions to benefit from one another's prior training without accessing source data or requiring further source-side optimization.

Importantly, CASA supports reciprocal rather than one-directional knowledge transfer. Each participant can designate its existing model as an anchor, incorporate expertise from other models in the shared pool, and obtain a target-specific adapted model using its own unlabeled inputs. Different participants can therefore derive models tailored to their respective scenarios and modality requirements, without constructing a single universal model. This provides an alternative pathway for reusing independently acquired expertise when coordinated training is impractical.

Nevertheless, model-level collaboration is not equivalent to a formal privacy guarantee. Although raw records are not exchanged, sharing model checkpoints may still expose information about their training data. Appropriate authorization and further privacy assessment are therefore necessary, particularly in clinical applications.

\subsection{Capability Preservation versus Expansion}

Capability preservation and modality expansion represent two complementary but distinct objectives. Preservation concerns whether external knowledge disrupts the anchor's established capabilities, whereas expansion concerns whether the model can effectively exploit additional input modalities. Success in one does not necessarily imply success in the other.

CASA addresses these objectives through selective knowledge sharing and target-side adaptation. CSAP explicitly retains the anchor parameters in the anchor-preserved channels, while ACCP regulates the initial contribution of external experts. Dual TTA further adjusts knowledge integration using unlabeled target inputs. However, parameter-level preservation does not guarantee unchanged model behavior, since shared-channel updates and normalization adaptation can still affect overall predictions.

For modality expansion, inheriting a source expert's modality projector provides an input pathway for previously unsupported modalities, but does not guarantee that the resulting features are informative in the target domain. Additional modalities may introduce noisy or redundant evidence, and the model may not reliably exploit complementary information~\citep{wang2020multimodal}. These considerations motivate evaluating native-modality preservation and expanded-modality performance separately rather than treating multimodal expansion as an automatic improvement.

\subsection{Limitations and Future Directions}

First, CASA currently assumes a shared backbone architecture and compatible LoRA configurations. Using the same Mistral-7B backbone and LoRA configuration allows us to investigate parameter conflicts while controlling architectural differences. Our experiments also focus on a compact pool of three experts. Extending the framework to heterogeneous architectures or larger expert pools introduces additional challenges in parameter alignment, expert selection, and scalable conflict assessment~\citep{cui2026transport}.

Second, modality expansion currently relies on projectors inherited from source experts and kept frozen during adaptation. Although this avoids additional projector training, source-domain projectors may not produce equally informative representations under different target distributions. Future work could investigate when and how unlabeled target-side projector adaptation improves cross-scenario transfer.

Finally, our evaluation on public datasets provides a controlled investigation of post-hoc model collaboration, but does not fully establish its effectiveness in real multi-institutional clinical deployments. Moreover, prediction-based adaptation may remain sensitive to target-domain class imbalance and unreliable model predictions. Future work should validate the framework using independently developed hospital models, examine more challenging distribution shifts, and systematically assess the privacy risks associated with checkpoint exchange~\citep{carlini2021extracting}.

\section{Conclusion}
\label{conclusion}

This work investigates reciprocal, post-hoc knowledge collaboration among independently trained multimodal depression recognition models. We propose CASA, a conflict-aware and target-adaptive framework that integrates external expertise through factor-specific conflict calibration (ACCP), anchor-preserving rank-channel partitioning (CSAP), and unlabeled target-side adaptation (Dual TTA).

Experiments on AVEC, EATD, and D-Vlog demonstrate that CASA improves or preserves recognition performance across the evaluated native-modality configurations and achieves competitive performance against dedicated supervised models under expanded-modality configurations. Further analysis shows that parameter conflicts provide useful, although incomplete, indications of knowledge compatibility, supporting the need for selective sharing and target-specific adaptation.

More broadly, our findings suggest that independently trained models need not remain isolated endpoints of individual training processes. Through reciprocal model-level collaboration, existing expertise can be reused to preserve established capabilities and extend models to additional modalities, offering a complementary approach to multimodal capability development when source data and further source-side training are unavailable.

\backmatter

\bibliography{sn-bibliography}%

\end{document}